\documentclass[sigconf,10pt,nonacm]{acmart}

\usepackage{balance}

\usepackage{amsfonts}

 \usepackage{amsmath}
\usepackage{comment}
\usepackage{cancel}

\def\BibTeX{{\rm B\kern-.05em{\sc i\kern-.025em b}\kern-.08emT\kern-.1667em\lower.7ex\hbox{E}\kern-.125emX}}

\copyrightyear{2019} 
\acmYear{2019} 
\setcopyright{acmcopyright}
\acmConference[PODS'19]{38th ACM SIGMOD-SIGACT-SIGAI Symposium on Principles of Database Systems}{June 30-July 5, 2019}{Amsterdam, Netherlands}
\acmBooktitle{38th ACM SIGMOD-SIGACT-SIGAI Symposium on Principles of Database Systems (PODS'19), June 30-July 5, 2019, Amsterdam, Netherlands}
\acmPrice{15.00}
\acmDOI{10.1145/3294052.3319682}
\acmISBN{978-1-4503-6227-6/19/06}

\begin{document}

\title{The Selfish Models Property:\\Bounding the Complexity of Query Containment and Entailment Problems}

\author{Hubie Chen}
\authornote{Acknowledges the support of Spanish Project TIN2017-86727-C2-2-R.}
\affiliation{Dept.\ of Informatics\\
King's College London\\
London, United Kingdom\\
}
\email{hubie@kcl.ac.uk}

\begin{abstract}
Query containment is the fundamental problem of deciding,
given two database queries, if 
the result of the first query is
always contained in the result of the second query.
For a number of established query classes, 
an instance of this problem can be decided by 
computing a set of models of the first query, 
and then
evaluating
the second query on each of the models.
We formalize this phenomenon by introducing
the \emph{selfish models property}; 
this property gives an avenue for establishing
both the decidability of and complexity upper bounds for
containment problems.
Using this property,
we show how existing results can be uniformly derived,
and we present two significant novel positive results
for first-order query containment problems, 
exhibiting complexity upper bounds for containment problems
that were not previously known to be decidable.
\end{abstract}

\begin{CCSXML}
<ccs2012>
<concept>
<concept_id>10003752.10003777.10003778</concept_id>
<concept_desc>Theory of computation~Complexity classes</concept_desc>
<concept_significance>500</concept_significance>
</concept>
<concept>
<concept_id>10003752.10003777.10003779</concept_id>
<concept_desc>Theory of computation~Problems, reductions and completeness</concept_desc>
<concept_significance>500</concept_significance>
</concept>
<concept>
<concept_id>10003752.10003777.10003787</concept_id>
<concept_desc>Theory of computation~Complexity theory and logic</concept_desc>
<concept_significance>500</concept_significance>
</concept>
<concept>
<concept_id>10003752.10003790.10003799</concept_id>
<concept_desc>Theory of computation~Finite Model Theory</concept_desc>
<concept_significance>500</concept_significance>
</concept>
</ccs2012>
\end{CCSXML}

\ccsdesc[500]{Theory of computation~Complexity classes}
\ccsdesc[500]{Theory of computation~Problems, reductions and completeness}
\ccsdesc[500]{Theory of computation~Complexity theory and logic}
\ccsdesc[500]{Theory of computation~Finite Model Theory}

\keywords{computational complexity;
query containment;
finite model theory}

\maketitle

\newtheorem{prop}[theorem]{Proposition}
\newtheorem{observation}[theorem]{Observation}
\newtheorem{remarkcore}[theorem]{Remark}
\newtheorem{examplecore}[theorem]{Example}

\newenvironment{remark}
  {\begin{remarkcore}\rm}
  {\hfill $\Box$\end{remarkcore}}

\newcommand{\Q}{\mathbb{Q}}

\newcommand{\rela}{\mathbf{A}}
\newcommand{\relb}{\mathbf{B}}
\newcommand{\relc}{\mathbf{C}}
\newcommand{\reld}{\mathbf{D}}

\newcommand{\fancya}{\mathcal{A}}
\newcommand{\fancyc}{\mathcal{C}}
\newcommand{\fancym}{\mathcal{M}}

\newcommand{\restr}{\upharpoonright}

\renewcommand{\matrix}{\mathrm{matrix}}
\newcommand{\ar}{\mathrm{ar}}

\renewcommand{\S}{\mathcal{S}}

\newcommand{\entail}{\mathsf{ENTAIL}}
\newcommand{\finentail}{\mathsf{FIN}\textup{-}\mathsf{ENTAIL}}

\newcommand{\pentail}{\mathsf{p}\textup{-}\mathsf{ENTAIL}}
\newcommand{\pfinentail}{\mathsf{p}\textup{-}\mathsf{FIN}\textup{-}\mathsf{ENTAIL}}

\newcommand{\disj}{\mathrm{Disj}}

\newcommand{\image}{\mathsf{image}}

\newcommand{\numu}{\sharp u}
\newcommand{\nume}{\sharp e}

\newcommand{\free}{\mathsf{free}}
\newcommand{\appears}{\mathsf{appears}}

\newcommand{\cq}{\mathrm{CQ}}
\newcommand{\acq}{\mathrm{ACQ}}
\newcommand{\ucq}{\mathrm{UCQ}}
\newcommand{\epq}{\mathrm{EPQ}}
\newcommand{\qcqqs}{\mathrm{QCQ}_{\mathrm{QS}}}
\newcommand{\pfoqs}{\mathrm{PFO}_{\mathrm{QS}}}
\newcommand{\pitwopfoqs}{\Pi_2\textup{-}\mathrm{PFO}_{\mathrm{QS}}}

\renewcommand{\P}{\mathsf{P}}
\newcommand{\NP}{\mathsf{NP}}
\newcommand{\coNP}{\mathsf{coNP}}
\newcommand{\coNEXP}{\mathsf{coNEXP}}

\newcommand{\hnote}[1]{({\bf Hubie note:} #1)}

\section{Introduction}

\subsection{Background}

Query containment is the computational problem
of deciding, given two database queries,
if the result of the first query is always
contained in the result of the second query;
in logical formulation, it is the problem 
of deciding if a query \emph{entails} a second one.
This is a fundamental query reasoning problem
that enjoys applications to and connections
with many areas of database theory, 
including query optimization~\cite{ChandraMerlin77-optimal,SagivYannakakis80-equivalences,AbiteboulHullVianu95-foundationsdatabases}, 
view-based query answering~\cite{LMSS95-answering-queries-using-views,CGLV03-view-based-containment},
and data integration~\cite{Lenzerini02-integration-theoretical}.
While this problem has been studied over the years relative
to many different types of database queries,
we focus in this article on the fundamental class of 
\emph{first-order queries}, queries 
formalizable in first-order logic.
We also focus our discussion on \emph{Boolean queries},
which are queries that, when evaluated on a structure,
yield either true or false; in logical formulation,
these correspond to \emph{sentences}, that is,
formulas not having free variables.
This focus is not restrictive in that,
by standard arguments, the results that we present
can be extended to non-Boolean queries.
It is well-known that, on general first-order queries,
query containment is undecidable; 
in fact, this undecidability result holds
even when one considers just query containment
between positive first-order 
queries~\cite[Theorem 4.12]{ChenMadelaineMartin15-containment}.

There are important classes of queries
where the problem of query containment
is computably decidable,
and where deciding
if a query $\phi$ is contained in a query $\psi$
can be reduced to checking
that $\psi$ holds on a finite set of models of $\phi$.
The most prominent and well-known example 
of a query class exhibiting this phenomenon
is the class of \emph{conjunctive queries},
which can be described logically as first-order queries
built from conjunction and existential quantification.
The classical work of Chandra and Merlin~\cite{ChandraMerlin77-optimal}
showed
that each conjunctive query $\phi$
can be efficiently mapped to a model $\rela[\phi]$
of $\phi$
having the property that
 $\phi$ entails another conjunctive query $\psi$
if and only if $\psi$ evaluates to true on $\rela[\phi]$;
since query evaluation for conjunctive queries is in $\NP$,
this places query containment for such queries
in $\NP$ as well.
As another example, 
the class of \emph{existential positive queries}---the
extension of conjunctive queries where disjunction
is also permitted---exhibits this phenomenon;
here, it is known that each such query $\phi$ 
can be mapped to a finite set $\fancya^{\phi}$ 
of models of $\phi$ whereby another such query $\psi$
contains $\phi$ if and only if $\psi$ is true
on each structure in $\fancya^{\phi}$
(this is due to Sagiv and Yannakakis~\cite{SagivYannakakis80-equivalences},
and there is a modern examination~\cite{BovaChen14-width-ep,
BovaChen15-eplogic} of the associated theory).
Let us refer to the phenomenon of reducing
query containment of $\phi$ in $\psi$
to query evaluation of $\psi$ on certain $\phi$-models
as the \emph{selfish models phenomenon};
typically, the $\phi$-models used---the
\emph{selfish models}---strongly reflect 
the structure of $\phi$, and exhibit no dependence
on $\psi$ (as in the above two examples)
or a minimal dependence on $\psi$.
This phenomenon can be used in a number of situations
to derive the decidability of
and desirable complexity upper bounds
on query containment problems.

Beyond 
the ability to derive positive results on
the computability and complexity
status
of query containment problems, there is another reason
for our interest in the selfish models phenomenon.
There are now a number of dichotomy theorems 
that comprehensively describe,
starting from a base class of queries
(such as conjunctive queries),
the subclasses (of the class) on which query evaluation
is computationally tractable~\cite{Grohe07-otherside,ChenGrohe10-succinct,Chen14-existentialpositive,ChenMarx13-blocksorted,Marx13-hypergraph-csp-jacm,ChenMueller15-fineclass,ChenMengel15-pp-icdt,ChenDalmau16-decomposingquantified,ChenMengel16-pods-ep-counting,ChenMueller17-hierarchy,Chen17-jacm-frontier,ChenMueller17-embedding-path,ChenMengel17-lics-logic-counting}.
To establish the hardness results
for such dichotomy theorems,
one typically exhibits a reduction
from a known hard problem.
In a number of cases, selfish models are used
as a key component of these reductions;
in particular,
it is often gainful for a reduction
to produce instances
whose structure is some form of product
of a selfish model with a structure based on
an instance of a hard problem,
as the evaluation of a query on a selfish model thereof
often has a very restricted and 
reasonably analyzable form~\cite{Grohe07-otherside,Chen14-existentialpositive,
ChenMarx13-blocksorted,ChenMueller15-fineclass,ChenMueller17-hierarchy}.
A relatively non-trivial example of
such a use can be found in 
the hardness proof of a dichotomy theorem
on so-called \emph{block-sorted}
quantified conjunctive queries~\cite{ChenMarx13-blocksorted}.

Despite the prominence, importance, and relevance
of the selfish models phenomenon, 
there has not been 
(to our knowledge)
any theoretical framework
for uniformly and tightly presenting
positive results on query containment problems
exhibiting this phenomenon.
It is possible to reduce query containment to 
satisfiability;
precisely, a query $\phi$ is not contained in a query $\psi$
if and only if 
the query $\phi \wedge \neg \psi$ is satisfiable.
In cases where the queries are drawn from classes
exhibiting the selfish models phenomenon, 
one can restrict the satisfiability check to 
the selfish models; for example, 
for conjunctive queries, the given query 
$\phi \wedge \neg \psi$
is satisfiable if and only if it is satisfied
by $\rela[\phi]$, and for existential positive
queries, the given query is satisfiable
if and only if it is satisfied by a member of 
$\fancya^{\phi}$.
In such cases, the class of queries 
$\phi \wedge \neg \psi$ has a strong form of
the \emph{finite model property}, namely,
there is an algorithm that computes,
given one of these queries, a bound on 
the size of structures that need to be considered
to determine satisfiability
(in that such a query is satisfiable if and only
if it is satisfied by a finite structure 
whose size is within the bound).
However, the canonical algorithmic technique 
corresponding to the finite model property is to guess
a structure within the size bound and then 
evaluate the query on the structure.
In general, this technique may be inefficient
and may not tightly
indicate the complexity of query containment
in cases where the selfish models of a query $\phi$ 
can be computed
directly from $\phi$,
or
in cases where query evaluation on 
queries of the form $\phi \wedge \neg \psi$ exhibits higher
complexity than query evaluation on the 
considered queries $\psi$; 
the latter occurs for conjunctive queries
and existential positive queries.
Let us indeed remark here that the classical query classes
discussed here as examples (conjunctive queries and existential positive queries),
as well as most of the query classes considered throughout the article, are \emph{positive} in that negation
is not present; thus, the reduction to satisfiability,
which uses negation, results in queries that are 
outside of the classes into which the original queries fall.

\subsection{Contributions}

This article contains a few different forms of
contributions, which we now turn to describe.

\subsubsection*{The selfish models property}
We provide a theoretical framework for analyzing query containment
problems demonstrating 
the selfish models phenomenon
by defining
the \emph{selfish models property}
(Section~\ref{sect:smp}).
In particular, we first give a basic definition
(Definition~\ref{def:smp}) of what it means for a pair of query classes
to have the selfish models property;
when this holds, query containment 
of a query of the first class in a query of the second class
is decidable.
In addition, when the selfish models property holds,
it is guaranteed that containment coincides
with finite containment (that is, containment
restricted to finite structures); this is essentially
because the selfish models are by definition finite.
Building on this first definition,
we then define what it means
for a pair of query classes
to have the selfish models property 
via a pair of complexity classes $(\fancyc,\fancyc')$;
this second definition 
(Definition~\ref{def:smp-complexity})
allows us to present
complexity bounds on query containment problems.
Roughly speaking, the first complexity class $\fancyc$
bounds the complexity of generating the 
selfish models for queries in the first class,
whereas the second complexity class $\fancyc'$
bounds the complexity of evaluating
queries in the second class on the generated
selfish models.The first complexity class $\fancyc$ is required
to have a definition based on machines that
permit oracle relativization;
the particular formalization is in terms of
what we call \emph{$\wedge$-oracle machines},
which are oracle machines that accept
an input if and only if, in the 
computation tree of the input, all 
oracle calls made return \emph{accept}.

We believe that the selfish models property 
is worth formalizing because it permits the
uniform derivation of a number of 
positive complexity results on query containment problems,
and because it provides a conceptual framework
for conveniently understanding and reasoning about
query containment problems.
Moreover, such a formalization opens up the possibility
of proving that versions of the technique at hand
do not apply to certain query containment problems,
thus providing a more detailed, refined viewpoint on such problems
and a scheme for organizing such problems.

\subsubsection*{Capture of existing results}
We present a number of examples of query containment
problems where the complexity can be bounded
by establishing the selfish models property
(throughout Section~\ref{sect:smp}).
All of the complexity results
(in this section)
are either known or are readily derivable from
known techniques, and there is no claim whatsoever
to any of these results being novel.
Rather, there is a claim to the novelty of the viewpoint;
the point of presenting these results
is to evidence the utility of the selfish models property,
by showing that this property permits an avenue
for the clean, uniform derivation 
of these complexity results.
Let us also point out that, as discussed throughout the section,
 all of the 
positive complexity
results derived here are optimal in that
when a query containment problem is shown to be
in a complexity class $\fancyc$ above $\P$, it is
the case that the problem is also $\fancyc$-complete.

\subsubsection*{Novel positive results for first-order query containment}
Using the selfish models property,
we present significant novel positive results
for first-order query containment problems.
The queries under study are formulated in 
multi-sorted first-order logic,
in particular, in a specific such logic
that we call \emph{quantifier-sorted logic}.
Quantifier-sorted logic has two sorts, denoted
by $u$ and $e$;
universally quantified variables must have sort $u$,
while
existentially quantified variables must have sort $e$.
In quantifier-sorted logic, we study two
query containment problems.
\begin{itemize}

\item 
First, we study the problem of deciding
if a \emph{quantified conjunctive query} is contained
in a positive query (Section~\ref{subsect:qcq-on-left}).  
By \emph{quantified conjunctive queries},
we refer to the extension of conjunctive queries
where universal quantification is also permitted.
We show that the selfish models property
applies to this containment problem,
and derive an $\NP$ upper bound for this problem.
This is optimal, since this problem 
is $\NP$-hard; it vastly generalizes the containment
problem for conjunctive queries.

\item 
Second, we study 
the problem of deciding of a positive query is contained in
another positive query that is in prenex form and has a $\Pi_2$ quantifier prefix;
so, we restrict the second query
to allowing a single universal-existential quantifier alternation 
(Section~\ref{subsect:one-alternation}).
We show that the selfish models property
applies to this containment problem, and use
it to obtain a $\coNEXP^{\NP}$ complexity upper bound for this problem.

\end{itemize}

Let us emphasize that (to our knowledge)
both of the containment problems studied were not
known to be computably decidable, prior to this work.

Both of these positive results rely on 
a presentation of and study of
selfish models for positive queries
in quantifier-sorted logic
(Section~\ref{subsect:selfish-models}).
It is readily seen that the selfish models presented
here coincide with the known ones for 
conjunctive queries and for existential positive queries.
The developed theory can thus be viewed as
a vast and strong generalization of the classical
theory of Chandra and Merlin~\cite{ChandraMerlin77-optimal}
and of Sagiv and Yannakakis~\cite{SagivYannakakis80-equivalences}.

As discussed in the article
(Remark~\ref{remark:multiple-sorts}), 
these positive results extend to generalizations
of quantifier-sorted logic where multiple sorts
are permitted, each sort is designated
as having universal type or existential type,
and the sort of each variable must have the type corresponding
to the way in which it is quantified.
We remark that the \emph{block-sorted} queries
studied in previous work~\cite{ChenMarx13-blocksorted}
can be viewed as such a generalization.

Regarding the first positive result here,
it was recently shown by Bova and Mogavero that containment of
quantified conjunctive queries in one-sorted
first-order logic is in $\NP$~\cite{BovaMogavero17-herbrand};
this result followed a prior result
showing decidability of this problem~\cite{ChenMadelaineMartin15-containment}.
Our first result is incomparable to this recent result;
the recent result studies containment
of a quantified conjunctive query in another such query
in one-sorted logic,
whereas we study containment
of a quantified conjunctive query in a positive query
in quantifier-sorted logic.
Moreover, in our view, our treatment reveals a more informative
characterization of when containment holds
(Theorem~\ref{thm:qcq-fresh-characterization}),
since it explicitly presents selfish models and bounds the size of the selfish models
that need to be considered.

\section{Preliminaries}

When $f: A \to B$ and $g: B \to C$ are maps,
we sometimes use $g(f)$ to denote their composition.
When $f: A \to B$ is a map and $S \subseteq A$,
we use $f(S)$ to denote $\{ f(a) ~|~ a \in S \}$;
and, we use $f \restr S$ to denote the restriction of
$f$ to $S$.
When $A$ and $B$ are sets, 
we sometimes use $[A \to B]$ to denote
the set of all maps from $A$ to $B$.

\subsection{Logic}

In this article, we formulate our results
logically, and we deal primarily with
relational first-order logics and fragments thereof.
We assume basic familiarity with the syntax 
and semantics of first-order logic.
In particular, we work with 
usual one-sorted first-order logic
in Section~\ref{sect:smp},
and then work with a multi-sorted first-order logic
in Section~\ref{sect:quantifier-sorted-logic},
which is introduced and defined in that section.
Here, we recall and set some conventions and notation
to be used.

In the context of one-sorted first-order logic,
a \emph{signature} is a finite set of
relation symbols; each relation symbol 
has associated with it an \emph{arity},
which is a natural number.
We use the symbols $\rela, \relb, \ldots$
to denote structures,
and the corresponding symbols $A, B, \ldots$
to denote their respective universes.
A structure is \emph{finite} if its universe is finite.
In computational contexts, a natural representation
of structures, which we will use,
is the \emph{explicit representation}
whereby each relation is represented by
an explicit list of the tuples that it contains.

When $\phi$ is a formula, we use
$\free(\phi)$ to denote the set of free variables
of $\phi$.  In general, we say that a formula $\phi$
is a \emph{sentence} when $\free(\phi) = \emptyset$.
A formula $\phi$
 is \emph{prenex} or \emph{in prenex form}
if it has the form
$Q_1 v_1 \ldots Q_n v_n \phi'$
where $\phi'$ is quantifier-free, that is,
if all of the quantification occurs in the front of the
formula; when $\phi$ is prenex,
we refer to the quantifier-free part $\phi'$
as the \emph{matrix} of $\phi$, and denote it by
$\matrix(\phi)$.
We generally assume that, in a prenex formula,
 no variable is quantified twice,
and also that each variable that is quantified
is an element of $\free(\matrix(\phi))$.
It is readily verified that a formula can
be converted to a logically equivalent prenex formula
in polynomial time, and we thus often assume
formulas to be in prenex form.
We use the term \emph{atom} to refer to an atomic 
formula $R(v_1, \ldots, v_k)$ that is
the application of a relation symbol to a tuple of 
variables.

We use the term \emph{logic} to refer to 
a class of logical sentences.
We assume that for each logic under discussion,
the problem of
deciding if a given string represents a sentence in the logic
is polynomial-time decidable;
we also assume that
it is computable to decide, given a 
sentence $\phi$ in a logic
and a finite structure $\relb$,
whether or not $\relb \models \phi$.

We define the following logics.
The logic of \emph{conjunctive queries},
denoted by $\cq$, is the class of 
sentences built from atoms, conjunction,
and existential quantification.
The logic of \emph{unions of conjunctive queries},
denoted by $\ucq$,
is the class of sentences having the form
$\phi_1 \vee \cdots \vee \phi_k$
where each $\phi_i$ is a conjunctive query.
The logic of \emph{existential positive queries},
denoted by $\epq$,
is the class of 
sentences built from atoms, conjunction,
disjunction,
and existential quantification.
Clearly, we have $\cq \subseteq \ucq \subseteq \epq$.

When $\phi$ and $\psi$ are sentences,
we say that $\phi$ \emph{entails} $\psi$
when for every structure $\relb$,
it holds that $\relb \models \phi$
implies $\relb \models \psi$;
we say that $\phi$ \emph{finitely entails} $\psi$
when for every finite structure $\relb$,
it holds that $\relb \models \phi$
implies $\relb \models \psi$.
For a pair of logics $(\Phi,\Psi)$,
we say that
\emph{entailment and finite entailment coincide}
when
for all $\phi \in \Phi$ and $\psi \in \Psi$,
it holds that $\phi$ entails $\psi$ if and only if
$\phi$ finitely entails $\psi$.

For the logic $\cq$ of conjunctive queries,
there is a neat and well-known characterization
of entailment.
For each prenex conjunctive query 
$\phi = \exists v_1 \ldots \exists v_n \matrix(\phi)$,
define $\rela[\phi]$ to be the structure
with universe $\{ v_1, \ldots, v_n \}$
and where, for each relation symbol $R$,
it holds that
$$R^{\rela[\phi]} = \{ (w_1, \ldots, w_k) ~|~
\textup{$R(w_1, \ldots, w_k)$ occurs in $\matrix(\phi)$} \}.$$
The following theorem is now classical.
\begin{theorem} (Chandra-Merlin~\cite{ChandraMerlin77-optimal})
\label{thm:chandra-merlin}
Let $\phi, \psi \in \cq$, and assume $\phi$ to be prenex.
The following are equivalent:
\begin{itemize}

\item $\rela[\phi] \models \psi$
\item $\phi$ entails $\psi$
\item $\phi$ finitely entails $\psi$

\end{itemize}
In particular, it holds that $\rela[\phi] \models \phi$.
\end{theorem}
It follows immediately from this theorem
that entailment and finite entailment coincide
for $(\cq,\cq)$.

\subsection{Complexity}

Let $(\Phi, \Psi)$ be a pair of logics.
We define $\entail(\Phi,\Psi)$ 
to be 
the computational problem of deciding,
given a pair $(\phi,\psi)$ where $\phi \in \Phi$ and
$\psi \in \Psi$,
whether or not $\phi$ entails $\psi$.
Analogously, we define $\finentail(\Phi,\Psi)$
to be 
the computational problem of deciding,
given a pair $(\phi,\psi)$ where $\phi \in \Phi$ and
$\psi \in \Psi$,
whether or not $\phi$ finitely entails $\psi$.
We tacitly assume that, in instances of
these problems, 
each sentence is presented with an associated
signature, and that attention is restricted
to instances where the signatures of $\phi$ and $\psi$
are equal.

We assume familiarity with typical complexity classes
based on time and space bounds, as presented in standard references
(such as the book by Papadimitriou~\cite{Papadimitriou95-complexity}).
Whenever we discuss completeness for a complexity class, 
it is with respect to many-one polynomial-time reducibility.
By a \emph{machine class}, we refer to a complexity
class $\fancyc$ defined as the class of languages
of particular types of machines;
we assume that the machines under consideration
may permit access to an oracle via oracle calls.
We always use 
established complexity classes and
the standard machines used to define them.
For example, $\P$ is a machine class;
it is conventionally 
defined as the class of languages of
polynomial-time deterministic Turing machines,
and there is a well-established notion
of oracle access for such machines.
As another example, $\coNP$ is a machine class;
it is typically defined as the class of languages
of
polynomial-time conondeterministic Turing machines,
and again for such machines there 
is a well-established notion of oracle access.
When $\fancyc$ is a machine class, 
by a \emph{$\fancyc$-machine}, we mean a machine of the type
used to define $\fancyc$;
by an \emph{oracle $\fancyc$-machine}, 
we mean an oracle machine of the type used
to define $\fancyc$.
When $M$ is an oracle machine and $L'$ is a language,
we use $M^{L'}$ to denote the combined machine
where oracle calls made by $M$ are resolved using
the language $L'$.
As usual, when $\fancyc$ 
is a machine class 
and $\fancyc'$ 
is a complexity classs, we use $\fancyc^{\fancyc'}$
to denote the class of languages
that are decided by combined machines $M^{L'}$
where $M$ is an oracle $\fancyc$-machine
and $L'$ is a language in $\fancyc'$.

We will make use of the following non-standard 
but natural notion.
When $\fancyc$ is a machine class and 
$M$ is an oracle $\fancyc$-machine,
we say that $M$ is
a \emph{$\wedge$-oracle $\fancyc$-machine}
if on any input, the machine $M$ accepts
if and only if,
in the input's computation tree,
each oracle call returned accept.
Typically, when we use such machines,
they are oracle $\fancyc$-machines
for machine classes $\fancyc$ that are defined
in terms of deterministic or conondeterministic machines.
Let $\fancyc'$ be a complexity class.
We use $\fancyc^{\wedge \fancyc'}$
to denote the class of languages
that are decided by combined machines
$M^{L'}$ where $M$ is a $\wedge$-oracle $\fancyc$-machine,
and $L'$ is a language in $\fancyc'$.
When $\fancyc$ is a machine class and  $\fancyc'$ is a complexity class,
it clearly holds that 
$\fancyc^{\wedge \fancyc'} \subseteq
 \fancyc^{\fancyc'}$.

To discuss a particular example, let us consider
the case that $\fancyc = \P$ and $\fancyc' = \NP$.
It is straightforward to verify that
$\P^{\wedge \NP} = \NP$.
Notice, however, that in this case $\P^{\wedge \NP}$ is, a priori,
not obviously equal to $\P^{\NP}$; 
it is known and is straightforward to verify that $\coNP \subseteq \P^{\NP}$,
whereas it is not known if $\coNP \subseteq \NP$.

\section{The Selfish Models Property}
\label{sect:smp}

We begin by presenting our initial version of the \emph{selfish models property}.

\begin{definition}
\label{def:smp}
A pair $(\Phi,\Psi)$ of logics has the 
\emph{selfish models property}
if there exists a computable function $s: \Sigma^* \to \Sigma^*$
and a polynomial-time computable function
$p: \Sigma^* \to \Sigma^*$
such that, for each $\phi \in \Phi$ and each $\psi \in \Psi$, 
$s(\phi,p(\psi))$ is equal to a finite set $S$ 
of finite structures
where:
\begin{itemize}

\item for each $\relb \in S$, it holds that $\relb \models \phi$,
and

\item 
if for each $\relb \in S$ it holds that $\relb \models \psi$,
then
$\phi$ entails $\psi$.

\end{itemize}
When the above conditions hold,
we say that 
\emph{$(\Phi,\Psi)$ has the selfish models property
with respect to $(s,p)$.}
\end{definition}

\begin{remark}
\label{remark:smp-explanation}
Definition~\ref{def:smp} 
can be intuitively explained in the following way.
The first requirement holds that $s(\phi,p(\psi))$ is 
a set of finite models of $\phi$.
The second requirement holds that, in order to decide
if $\phi$ entails $\psi$, it suffices to check that
$\psi$ is true on each structure in this set of
models.
The function $p$ can be conceived of as
an advice function that allows $s$ to take into 
account some information from $\psi$.
In most of the examples in this section, the
function $p$ will be constant and hence will play no real role;
in later applications, this function, when used,
will typically supply information about the size of $\psi$,
in particular, information about the number of variables
that $\psi$ uses.
\end{remark}

\begin{example}
\label{ex:cq-cq-selfish}
Let us argue that $(\cq,\cq)$
has the selfish models property.
Define $p$ to be the constant function $\epsilon$,
and
for each $\phi \in \cq$,
define $s(\phi,\epsilon) = \{ \rela[\phi] \}$.
It is known that $\rela[\phi] \models \phi$,
and it is also known that for $\psi \in \cq$
that $\rela[\phi] \models \psi$ if 
and only if $\phi$ entails $\psi$
(Theorem~\ref{thm:chandra-merlin}).
We therefore have that $(\cq,\cq)$
has the selfish models property with respect to
$(s,p)$.
\end{example}

\begin{example}
\label{ex:cq-epq-selfish}
Let us extend the previous example,
and argue that $(\cq,\epq)$ has the selfish models property.
Define $p$ and $s$
just as in the previous example
(Example~\ref{ex:cq-cq-selfish}).
We need to argue that,
for any $\phi \in \cq$ and $\psi \in \epq$,
if $\rela[\phi] \models \psi$,
then $\phi$ entails $\psi$.
We use the known fact 
(discussed below in Example~\ref{ex:epq-epq})
that
each sentence in $\epq$
is logically equivalent to a disjunction
$\psi_1 \vee \cdots \vee \psi_k$
where it holds that each disjunct
$\psi_i$ is contained in $\cq$.
If $\rela[\phi] \models \psi$, then 
there exists $i \in \{ 1, \ldots, k \}$
such that $\rela[\phi] \models \psi_i$;
from this, it follows that $\phi$ entails $\psi_i$,
and hence that $\phi$ entails $\psi$.
\end{example}

The following proposition identifies key consequences
of the selfish models property.  Namely, 
when the selfish models property holds on a pair of logics,
entailment and finite entailment coincide,
and are both decidable.

\begin{prop}
\label{prop:selfish-models-consequences}
Suppose that $(\Phi,\Psi)$ is a pair of logics that
has the selfish models property.
Then, the following hold:
\begin{itemize}

\item 
For $(\Phi,\Psi)$,
entailment and finite entailment coincide.

\item The problem $\entail(\Phi,\Psi)$ is decidable.

\item The problem $\finentail(\Phi,\Psi)$ is decidable.

\end{itemize}
\end{prop}

\begin{proof}
Consider the following algorithm:
given $\phi \in \Phi$ and $\psi \in \Psi$,
compute $s(\phi,p(\psi))$; 
for each $\relb$ in $s(\phi,p(\psi))$,
check if $\relb \models \psi$;
accept if each check returns true, and reject otherwise.
To establish the proposition, it suffices to show that
the following are equivalent, for each instance $(\phi,\psi)$:
(1) the algorithm accepts; (2) $\phi$ entails $\psi$;
and, (3) $\phi$ finitely entails $\psi$.
(1) implies (2) by the second requirement in 
Definition~\ref{def:smp}.
(2) implies (3) is straightforwardly verified to be true in general.
(3) implies (1), since 
each structure in $s(\phi,p(\psi))$
satisfies $\phi$ by the first requirement
in Definition~\ref{def:smp}, so
when $\phi$ finitely entails $\psi$,
each such structure satisfies $\psi$.
\end{proof}

\begin{example}
We obtain directly from Example~\ref{ex:cq-epq-selfish}
and Proposition~\ref{prop:selfish-models-consequences}
that, for the pair of logics
$(\cq,\epq)$,
entailment and finite entailment coincide,
and are both decidable.
This was already known, but the selfish models property
provides a general framework through which
we will be able to uniformly present 
a number of pairs of logics that enjoy 
these positive properties.
\end{example}

\begin{remark}
Suppose that $(\Phi,\Psi)$ is a pair of logics
such that entailment and finite entailment
coincide, and that
the problems $\entail(\Phi,\Psi)$ and $\finentail(\Phi,\Psi)$
are decidable.
Then, when $p$ is set to the identity function,
so that $p(\psi) = \psi$ for each $\psi \in \Psi$,
there exists a function $s$
such that $(\Phi,\Psi)$
has the selfish models property with respect to $(s,p)$.
Namely, 
define $s(\phi,\psi)$ to be the output of the 
following algorithm:
decide if $\phi$ entails $\psi$;
if so, output the empty set $\emptyset$,
otherwise
exhaustively search for a finite model 
$\relb$ of $\phi$ for which $\relb \not\models \psi$,
and output such a model
when found.
In the latter case, the exhaustive search must be
successful, since if $\phi$ does not entail $\psi$,
then $\phi$ does not finitely entail $\psi$,
and so 
there exists a finite model of $\phi$ as described.
There is thus a sense in which 
the converse to
Proposition~\ref{prop:selfish-models-consequences}
holds.
However, as indicated in 
Remark~\ref{remark:smp-explanation},
the function $p$ in this article will 
in general be constant or provide 
information about the size of the sentences $\psi$
to which it is applied; thus, the use of the function $p$
will generally veer away from the extreme
of $p$ simply acting as the identity function,
as in the argument just given.

Intuitively speaking, one may view the case where $p$ is constant
as a pure form of the selfish models property,
and conceive of $p$ in general as a means of grading the proximity to this pure form.
\end{remark}

We now give a generic way of
taking a pair $(\Phi,\Psi)$ of logics
having the selfish models property,
and extending this to another pair
$(\Phi',\Psi)$ of logics
having the selfish models property,
where $\Phi' \supseteq \Phi$.
For any logic $\Phi$,
define $\disj(\Phi)$ to be the class of 
disjunctions of 
sentences in $\Phi$,
that is, the class of sentences
of the form $\phi_1 \vee \cdots \vee \phi_k$
where each $\phi_i$ is in $\Phi$.
We assume that the standard semantics
are applied to such disjunctions.

\begin{prop}
\label{prop:disj}
If a pair $(\Phi,\Psi)$ of logics has the selfish models property,
then so does the pair $(\disj(\Phi),\Psi)$.
\end{prop}

\begin{proof}
Suppose that 
the functions $s, p$ witness that
$(\Phi,\Psi)$ has the selfish models property.
Define $s'$ so that
for all $\phi_1,\ldots,\phi_k \in \Phi$ and 
all strings $w \in \Sigma^*$,
it holds that 
$$s'(\phi_1 \vee \cdots \vee \phi_k,w) = 
s(\phi_1,w) \cup \cdots \cup s(\phi_k,w).$$
It is straightforward to verify that the functions $s',p$
witness that $(\disj(\Phi),\Psi)$
has the selfish models property.
\end{proof}

\begin{example}
\label{ex:disj-cq-epq}
Observe that $\ucq = \disj(\cq)$.
Thus, we obtain directly 
from Example~\ref{ex:cq-epq-selfish}
and Proposition~\ref{prop:disj}
that the pair of logics $(\ucq,\epq)$
has the selfish models property with respect
to a pair $(s',p)$ where $p$ is the constant
function $\epsilon$.
\end{example}

\begin{example}
\label{ex:epq-epq}
We now turn to show that the pair of logics $(\epq,\epq)$
has the selfish models property.
Our treatment is based 
on previous literature~\cite{SagivYannakakis80-equivalences,BovaChen15-eplogic}.

It is known that each sentence in $\epq$
is logically equivalent to one in $\ucq$.
This can be argued by showing that
that, for any existential positive formula
$\phi$, we can define by induction
a set of formulas $D(\phi)$
such that $\phi$ is logically equivalent
to $\bigvee_{\phi' \in D(\phi)} \phi'$.
This is performed as follows:
\begin{align*}
D(\alpha) &= \alpha  \hspace{5pt} \textup{ whenever $\alpha$ is an atom} \\
D(\exists x \phi) &= \{ \exists x \phi' ~|~ \phi' \in D(\phi) \} \\
D(\phi_1 \vee \phi_2) &= D(\phi_1) \cup D(\phi_2) \\
D(\phi_1 \wedge \phi_2) &= \{ \phi'_1 \wedge \phi'_2 ~|~ \phi'_1 \in D(\phi_1), \phi'_2 \in D(\phi_2) \} 
\end{align*}
Correctness of the equivalence is 
well-known and straightforwardly verified.

From the definition of $D(\cdot)$,
it is evident that
there in fact exists an algorithm that translates
an input sentence in $\epq$ 
to a logically equivalent sentence in $\ucq$:
given as input $\phi \in \epq$,
output 
$\phi_d = \bigvee_{\phi' \in D(\phi)} \phi'$.

So, let $(s',p)$ be the pair defined
in Example~\ref{ex:disj-cq-epq}; we have 
that $p$ is the constant function $\epsilon$.
Define $s''$ to be a function such that
$s''(\phi,\epsilon)$ is equal to
$s'(\phi_d,\epsilon)$, where $\phi_d$
is the result of the described translation.
It is then evident that
$(\epq,\epq)$ has the selfish models property
with respect to $(s'',p)$.
\end{example}

We next define a version of the selfish models property,
according to which a pair of logics may have this property
via a pair of complexity classes.
The purpose of introducing this version
of the selfish models property is to permit 
the derivation of upper bounds
on the complexity of entailment and finite entailment.

\begin{definition}
\label{def:smp-complexity}
Let $(\fancyc, \fancyc')$ be a pair where
$\fancyc$ is a machine class, and $\fancyc'$ is a complexity class.
A pair $(\Phi,\Psi)$ of logics has the
\emph{selfish models property
via $(\fancyc,\fancyc')$}
if there exist:

\begin{itemize}

\item  a computable function $s: \Sigma^* \to \Sigma^*$
and a polynomial-time computable function
$p: \Sigma^* \to \Sigma^*$
such that $(s,p)$ satisfy the criteria of 
Definition~\ref{def:smp},

\item  an $\wedge$-oracle $\fancyc$-machine $M$,
and

\item  a language $L'$ in $\fancyc'$

\end{itemize}

such that, for all $\phi \in \Phi$ and $\psi \in \Psi$,
the following hold:

\begin{itemize}

\item When $M$ is run on $(\phi,\psi)$,
the set of strings on which the oracle is called,
in the computation tree,
is equal to
$$\{ (\relb,\psi) ~|~ \relb \in s(\phi,p(\psi)) \}.$$

\item %
When $\relb$ is a 
structure in $s(\phi,p(\psi))$,
it holds that \\ $(\relb,\psi) \in L'$ if and only if
$\relb \models \psi$.

\end{itemize}
\end{definition}

In Definition~\ref{def:smp-complexity},
the condition on the behavior of $M$ requires that
the oracle calls made by the machine $M$ 
correspond exactly to the structures
in $s(\phi,p(\psi))$; in particular,
the oracle calls must be equal to $(\relb,\psi)$
over all such structures $\relb$.
The condition on the language $L'$
requires that
such a pair $(\relb,\psi)$ is in $L'$
if and only if $\relb \models \psi$.
Since by definition $M$ is an $\wedge$-oracle machine,
it accepts if and only if each oracle call
returned accept, that is,
if and only if $\relb \models \psi$
for each $\relb \in s(\phi,p(\psi))$.
By Definition~\ref{def:smp}
and the proof of Proposition~\ref{prop:selfish-models-consequences},
we have that $M^{L'}$ decides 
both $\entail(\Phi,\Psi)$ and $\finentail(\Phi,\Psi)$.
We thus obtain the following proposition.

\begin{prop}
\label{prop:smp-complexity}
Suppose that a pair $(\Phi,\Psi)$ of logics
has the selfish models property via $(\fancyc,\fancyc')$.
Then, each of the two problems 
$\entail(\Phi,\Psi)$, $\finentail(\Phi,\Psi)$ 
is
in $\fancyc^{\wedge \fancyc'}$.
\end{prop}

Together, Definition~\ref{def:smp-complexity}
and Proposition~\ref{prop:smp-complexity}
will allow us to give complexity upper bounds
on the problems
$\entail(\Phi,\Psi)$ and $\finentail(\Phi,\Psi)$.
In the rest of this section,
we give a number of examples of such complexity upper bounds.
We want to emphasize again the novelty 
in viewpoint that is presented here;
the complexity upper bounds are not new,
but they are derived in a uniform fashion 
via the selfish models property.
We also want to point out that all of the
upper bounds given in the rest of this section
are tight in that whenever we show that 
an entailment problem
is contained in a complexity class $\fancyc$,
it is the case that the entailment problem
is also $\fancyc$-complete; 
this is discussed in each situation.

\begin{remark}
In general, in using Definition~\ref{prop:smp-complexity},
we do not commit to any particular representation
of relational structures.
Rather, %
when using this definition,
any representation of structures,
even a very implicit one, may be used
to show that a pair of logics 
has the selfish models property.
\end{remark}

\begin{example}
\label{ex:ucq-epq-complexity}
We shall next consider the pair of logics
$(\ucq,\epq)$.
Define $s$ and $p$ as in Example~\ref{ex:cq-cq-selfish};
we then have $s(\phi,p(\psi)) = \{ \rela[\phi] \}$,
for each $\phi \in \cq$, $\psi \in \epq$,
and that $(\cq,\epq)$ 
has the selfish models property with respect to $(s,p)$.
Next, define $s'$ from $(s,p)$
as in the proof of Proposition~\ref{prop:disj}.
By that proposition,
as remarked in 
Example~\ref{ex:disj-cq-epq},
we have that $(\ucq,\epq)$ 
has the selfish models property with respect to $(s',p)$.
For each disjunction $\phi = \phi_1 \vee \cdots \vee \phi_k$
of conjunctive queries,
it holds that 
$s'(\phi, \epsilon) = 
\{ \rela[\phi_1], \ldots, \rela[\phi_k] \}$.

Under the explicit representation of structures,
this set of structures can clearly be computed
from $\phi$ in polynomial time:
simply loop over each disjunct $\phi_i$
and
compute each structure $\rela[\phi_i]$ in turn.
There is thus an $\wedge$-oracle $\P$-machine $M$
that fulfills the condition on $M$ in 
Definition~\ref{def:smp-complexity}:
for each disjunct $\phi_i$ of $\phi$,
the machine computes each structure $\rela[\phi_i]$
and
makes an oracle call on $(\rela[\phi_i], \psi)$;
it accepts if and only if every oracle call accepted.
Since query evaluation for $\epq$ 
on an explicitly represented structure
is in $\NP$,
we thus have that $(\ucq,\epq)$
has the selfish models property via $(\P,\NP)$.
Since $\P^{\wedge \NP} = \NP$,
we obtain by Proposition~\ref{prop:smp-complexity} that
the problems
$\entail(\ucq,\epq)$ and $\finentail(\ucq,\epq)$
are in $\NP$.

Let us remark that this complexity upper bound
is optimal in that $\entail(\ucq,\epq)$ is
$\NP$-complete.
Indeed, even the more restricted
problem $\entail(\cq,\cq)$ is $\NP$-complete;
this was shown in the article
of
Chandra and Merlin~\cite{ChandraMerlin77-optimal}.
\end{example}

The next example examines the pair of logics
$(\epq,\epq)$.  
We derive a $\Pi_2^p$ upper bound 
on entailment, and discuss its tightness; 
this forms an interesting
contrast to the $\NP$ upper bound just derived
for entailment for $(\ucq,\epq)$,
since $\epq$ and $\ucq$ have the same expressiveness
(this was discussed in Example~\ref{ex:epq-epq}).

\newcommand{\guess}{\mathsf{guess}}

\begin{example}
\label{ex:epq-epq-complexity}
Let us consider the pair of logics $(\epq,\epq)$ again.

As discussed in Example~\ref{ex:epq-epq},
each $\phi \in \epq$ is logically equivalent
to $\bigvee_{\phi' \in D(\phi)} \phi'$,
where the translation $D(\cdot)$ is given in that
example.
Let us define a recursive subroutine $\guess(\theta)$ 
using conondeterminism that,
when given an existential positive formula $\theta$,
guesses an element of $D(\theta)$.
When $\theta$ is an atom, $\guess(\theta)$ returns 
$\theta$.
When $\theta$ is of the form $\exists x \theta'$,
$\guess(\theta)$ returns $\exists x \hspace{1pt} \guess(\theta)$.
When $\theta$ is of the form 
$\theta_1 \vee \theta_2$,
$\guess(\theta)$ guesses an element $i \in \{ 1, 2 \}$,
and then returns
$\guess(\theta_i)$.
When $\theta$ is of the form
$\theta_1 \wedge \theta_2$,
$\guess(\theta)$ returns $\guess(\theta_1) \wedge \guess(\theta_2)$.
From the definition of $D(\cdot)$, it is evident
that the possible results of $\guess(\theta)$
are precisely the elements of $D(\theta)$.

From this, it can be readily seen
that there is a $\coNP$-machine $M$
satisfying the condition on $M$
in Definition~\ref{def:smp-complexity},
such that
the machine $M$,
on an input $(\phi,\psi)$ with $\phi,\psi \in \epq$, 
makes an oracle call on $(\rela[\phi'],\psi)$
for each $\phi' \in D(\phi)$.
In particular, the machine $M$ invokes
$\guess(\phi)$ to obtain a result $\phi'$;
it makes an oracle call on $(\rela[\phi'],\psi)$;
and, it accepts if and only if the oracle call did.
Here, we also assume use of the explicit representation
of structures.

We then have that $(\epq,\epq)$ has the selfish models
property via
the classes $(\coNP, \NP)$; recall that query evaluation for $\epq$
on an explicitly represented structure is in $\NP$.
Since $\coNP^{\wedge \NP} \subseteq \coNP^{\NP} = \Pi_2^p$,
we obtain 
from Proposition~\ref{prop:smp-complexity}
that 
each of the computational problems 
$$\entail(\epq,\epq),
\finentail(\epq,\epq)$$
is in $\Pi_2^p$.

These complexity upper bounds are tight,
as these problems are known to be $\Pi_2^p$-complete~\cite{SagivYannakakis80-equivalences,BovaChen15-eplogic}.
\end{example}

In the next couple of examples, we will consider
the class of \emph{acyclic} conjunctive queries, denoted by $\acq$.
The key property that we will use is that query evaluation of an acyclic conjunctive query
on an explicitly represented structure is in $\P$.
As the definition of \emph{acyclic conjunctive query} is both well-known
and not really needed in this extended abstract, we refer the reader to a 
reference~\cite{AbiteboulHullVianu95-foundationsdatabases} for the definition.

\begin{example}
Consider the pair of logics $(\ucq,\acq)$.  
Since $\acq \subseteq \epq$, we
have that $(\ucq,\acq)$ has the selfish models property with respect to the pair $(s',p)$
discussed in Example~\ref{ex:ucq-epq-complexity}.
To analyze this pair of logics with respect to Definition~\ref{def:smp-complexity},
observe first that we may take $M$ as in Example~\ref{ex:ucq-epq-complexity}.
Query evaluation of $\acq$ in this case, however, is in $\P$, and thus it is possible
to take $\fancyc' = \P$.  By Proposition~\ref{prop:smp-complexity},
we thus obtain that the problems $\entail(\ucq,\acq)$ and $\finentail(\ucq,\acq)$
are in $\P^{\wedge \P} = \P$.
\end{example}

\begin{example}
\label{ex:epq-acq-complexity}
Consider the pair of logics $(\epq,\acq)$.
Since $\acq \subseteq \epq$,
the machine $M$ given in Example~\ref{ex:epq-epq}
satisfies the requirement on this machine in Definition~\ref{def:smp-complexity}.
Since query evaluation of $\acq$ is in $\P$, it is also possible to take $\fancyc' = \P$.
From this, we thus obtain that the problems $\entail(\epq,\acq)$ and $\finentail(\epq,\acq)$
are in $\coNP^{\wedge \P} = \coNP$.

This complexity upper bound of $\coNP$ is tight
in that these problems are $\coNP$-complete.
Let us sketch a proof of $\coNP$-hardness.
First, we use the fact that query evaluation
on the queries
$$\theta_k = \forall y_1 \ldots \forall y_k \exists x \bigwedge_{i=1}^k E_i(y_i,x)$$
is $\coNP$-hard; this fact has been used in previous work,
such as that of the author~\cite{Chen17-jacm-frontier}.
On a high level, this is proved by reducing
from the complement of the \emph{clique} problem;
the universally quantified variables guess 
$k$ vertices from the graph at hand, and the
relations are configured in such a way that
there exists a value for the variable $x$
satisfying all of the atoms if and only if
the $k$ guessed vertices do not form a clique in the graph.
Now, let us argue that this query evaluation problem 
reduces to $\entail(\epq,\acq)$.
Given an instance $(\theta_k, \relb)$ of query evaluation,
we create an instance $(\phi,\psi)$ of the entailment
problem such that the sentences in $D(\phi)$
(where $D(\cdot)$ is the operator
from Example~\ref{ex:epq-epq})
are precisely (up to logical equivalence) 
the sentences $\phi_{(b_1,\ldots,b_k)}$,
over all $(b_1, \ldots, b_k) \in B^k$,
where 
$\rela = \rela[\phi_{(b_1,\ldots,b_k)}]$
is equal to the expansion of $\relb$ 
by the relations 
$U_1^{\rela} = \{ b_1 \}$, $\ldots$,
$U_k^{\rela} = \{ b_k \}$.
This is achieved by setting $\phi$ 
to be the conjunction of sentence $\phi^-$
such that $\rela[\phi^-] = \relb$,
with
$\bigwedge_{i = 1}^k \bigvee_{b \in B} U_i(b)$.
Set $\psi$ equal to be the following variant of
$\theta_k$:
$$\exists y_1 \ldots \exists y_k \exists x 
(\bigwedge_{i=1}^k E_i(y_i,x)) \wedge (\bigwedge_{i=1}^k U_i(y_i)).$$
It is then evident that $\relb \models \theta_k$
if and only if $\phi$ entails $\psi$.
\end{example}

We next give an example that is qualitatively different from the previous examples.
It does not fall strictly into our paradigm, but as discussed, it nearly does.

\begin{example}
\label{ex:dlo}
This example concerns the theory of the dense linear order without endpoints;
we supply a general reference~\cite[Section 5.3]{Hedman04-firstcourselogic} for the notions used.
In particular,
we consider a pair of logics $(\Phi,\Psi)$ where the first contains just a single sentence.
In particular, 
define $\phi$ to be an axiomatization of the named theory; the signature used throughout this example
consists of a single binary relation symbol $<$.  We overload the symbol $<$, and use it to denote
an interpretation of the syntactic symbol when this is clear from context.
Set $\Phi = \{ \phi \}$.

It is known that the first-order sentences entailed by $\phi$ are exactly those true
on the ordered rationals $(\Q,<)$.
Let us take $\Psi$ to be the set of all \emph{existential} sentences over the signature at hand;
by an \emph{existential} sentence,
 we mean a prenex sentence using only existential quantification.
For each $n \geq 1$, let $\relb_n$ denote the induced substructure of $(\Q,<)$
on $\{ 1, \ldots, n \}$.
Let $\psi = \exists v_1 \ldots \exists v_n \matrix(\psi)$ 
be any existential sentence with $n$ variables; 
it holds that 
$$(\Q,<) \models \psi \textup{ if and only if } \relb_n \models \psi.$$
The backward direction is clear, from the fact that $\relb_n$ is an induced substructure of $(\Q,<)$ and the assumption that $\psi$ is existential; 
for the forward direction, suppose that
$h: \{ v_1, \ldots, v_n \} \to \Q$ is an assignment such that
$$(\Q,<~), h \models~\matrix(\psi);$$ 
then, as $(\Q,<)$ is known to have a \emph{set transitive}
automorphism group, there exists an automorphism $\pi$ thereof such that
the image of $\pi(h)$ is contained in $\{ 1, \ldots, n \}$.
We then have
$(\Q,<), \pi(h) \models \matrix(\psi)$, implying that
$\relb_n, \pi(h) \models \matrix(\psi)$.

Take $p$ to be the polynomial-time computable function where $p(\psi)$
is equal to the number of variables in $\psi$, for each $\psi \in \Psi$,
and take $s(\phi,n)$ to be $\{ \relb_n \}$.
(Here, we assume that the numbers
at hand are represented in unary.)
The pair $(s,p)$ then satisfies the second condition in Definition~\ref{def:smp},
although it does not satisfy the first; 
indeed (as is well-known and relatively straightforward to verify), 
the sentence $\phi$ has no finite models!
It is clear that (with the unary representation)
given a pair $(\phi,\psi)$, 
it is possible to compute $s(\phi,p(\psi))$
in polynomial time.  Since existential sentences may be evaluated on structures in $\NP$,
we obtain an $\NP$ bound on the $\entail(\Phi,\Psi)$; 
given a pair $(\phi,\psi)$, compute $s(\phi,p(\psi))$, and then evaluate
$\psi$ on the single structure therein.
This argument follows the schema of Definitions~\ref{def:smp}
and~\ref{def:smp-complexity} and their respective propositions.

Note that $\entail(\Phi,\Psi)$ is known to be $\NP$-complete~\cite{BodirskyKara10-temporal},
and that this type of finitization technique has been previously studied~\cite{BodirskyMT13-semilattice},
under the moniker of \emph{sampling}.
\end{example}

We next present a relaxation of the selfish models property.
As in the original definition, it is required that, based on a pair
$(\phi,\psi)$, a finite set of structures can be computed,
but two of the original requirements are dropped:
first, the structures in the set are not required to be finite,
and second, the structures are not required to be models of $\phi$
(this allows one to accommodate situations such as 
that discussed in Example~\ref{ex:dlo}).

\begin{definition}
\label{def:lsmp}
A pair $(\Phi,\Psi)$ of logics has the 
\emph{loosely selfish models property}
if there exists a computable function $s: \Sigma^* \to \Sigma^*$
and a polynomial-time computable function
$p: \Sigma^* \to \Sigma^*$
such that, for each $\phi \in \Phi$ and each $\psi \in \Psi$, 
$s(\phi,p(\psi))$ is equal to a finite set $S$ 
of structures
where:
\begin{itemize}

\item 
It holds that $\phi$ entails $\psi$ if and only if
for each $\relb \in S$, it holds that $\relb \models \psi$.

\end{itemize}
When the above conditions hold,
we say that 
\emph{$(\Phi,\Psi)$ has the loosely selfish models property
with respect to $(s,p)$.}
\end{definition}

Here, we presume that, when one uses this definition, any representation
of structures as strings may be used.
We make the assumption that the following problem
is decidable: given a sentence $\psi$ in $\Psi$ and a string representation
of a structure, decide if $\psi$ is true on the structure.
Under this assumption,
we have the following analog of 
Proposition~\ref{prop:selfish-models-consequences}.

\begin{prop}
\label{prop:loosely-selfish-models-consequences}
Suppose that $(\Phi,\Psi)$ is a pair of logics that
has the loosely selfish models property.
Then, 
it holds that
the problem $\entail(\Phi,\Psi)$ is decidable.
\end{prop}

\begin{proof}
It is straightforward to verify that the algorithm
given in the proof of 
Proposition~\ref{prop:selfish-models-consequences}
decides the stated problem.
\end{proof}

We now give an analog of 
Definition~\ref{def:smp-complexity}.

\begin{definition}
\label{def:lsmp-complexity}
Let $(\fancyc, \fancyc')$ be a pair where
$\fancyc$ is a machine class, and $\fancyc'$ is a complexity class.
A pair $(\Phi,\Psi)$ of logics has the
\emph{loosely selfish models property
via $(\fancyc,\fancyc')$}
if the conditions of 
Definition~\ref{def:smp-complexity}
hold, with the modification that $(s,p)$ just
need to satisfy the criteria of Definition~\ref{def:lsmp}.
\end{definition}

We obtain the following analog of Proposition~\ref{prop:smp-complexity}.

\begin{prop}
\label{prop:lsmp-complexity}
Suppose that a pair $(\Phi,\Psi)$ of logics
has the loosely selfish models property via $(\fancyc,\fancyc')$.
Then, the problem
$\entail(\Phi,\Psi)$
is
in $\fancyc^{\wedge \fancyc'}$.
\end{prop}

Proposition~\ref{prop:lsmp-complexity} follows directly from
the given definitions and the fact 
(discussed prior to Proposition~\ref{prop:smp-complexity})
that 
Definition~\ref{def:lsmp-complexity} provides an $\wedge$-oracle $\fancyc$-machine
that accepts a pair $(\phi,\psi)$ if and only if
$\relb \models \psi$ for each $\relb \in s(\phi,p(\psi))$.

\section{Quantifier-sorted positive logic}
\label{sect:quantifier-sorted-logic}

\subsection{Multi-sorted logic}

We here describe the formalization of multi-sorted relational first-order logic
with which we will work.

A \emph{signature} is a pair $(\sigma, \S)$
where $\S$ is a set of \emph{sorts} and $\sigma$
is a finite set of relation symbols;
each relation symbol $R \in \sigma$ has associated with it
an element of $\S^*$
called the \emph{arity} of $R$ and denoted
$\ar(R)$.  Here, as usual, $\S^*$ denotes the set of all finite-length words
built with $\S$ as the underlying alphabet.

A \emph{structure} $\relb$ on signature $(\sigma, \S)$ 
consists of a family $B = \{ B_s ~|~ s \in \S \}$
of sets called the \emph{universe} of $\relb$,
and, for each symbol $R \in \sigma$,
an interpretation $R^{\relb} \subseteq B_{\ar(R)}$.
Here, for a word $w = s_1 \ldots s_k \in \S^*$, we use 
$B_w$ to denote the product $B_{s_1} \times \cdots \times B_{s_k}$.
In general, we use the symbols $\rela, \relb, \ldots$ to denote structures,
and $A, B, \ldots$ to denote their respective universes.
A structure $\relb$ is \emph{finite} if each member
$B_s$ of its universe is finite.
We generally assume that for any sort-indexed family $B = \{ B_s ~|~ s \in S \}$
of sets, the sets $B_s$ are pairwise disjoint.
When 
$A = \{ A_s ~|~ s \in \S \}$,
$B = \{ B_s ~|~ s \in \S \}$
are two such families indexed by the same set of sorts,
by a mapping $h: A \to B$, 
we mean a mapping that is defined on $\cup_{s \in \S} A_s$ and respects sorts in that
$h(A_s) \subseteq B_s$, for each $s \in \S$.

Two structures $\rela$ and $\relb$ are \emph{similar}
if they are defined
over the same signature $(\sigma, \S)$;
for two such structures,
a \emph{homomorphism} from $\rela$ to $\relb$
is a mapping $h: A \to B$ such that,
for each relation symbol $R \in \sigma$
and each tuple $(a_1, \ldots, a_k) \in R^{\rela}$,
it holds that $(h(a_1), \ldots, h(a_k) \in R^{\relb}$.
When $\rela$ and $\relb$ are similar structures
over signature $(\sigma, \S)$,
$\rela$ is a \emph{substructure} of $\relb$
if for each sort $s \in \S$ 
it holds that $A_s \subseteq B_s$,
and for each relation symbol $R \in \sigma$
it holds that $R^{\rela} \subseteq R^{\relb}$.

In formulas over signature $(\sigma, \S)$,
each variable $v$ has associated with it a sort $s(v)$ from $\S$.
The permitted atomic formulas are those having the form
$R(v_1, \ldots, v_k)$ where $R \in \sigma$ and $s(v_1) \ldots s(v_k) = \ar(R)$;
we refer to such an atomic formula as an \emph{atom}.

\subsection{Quantifier-sorted logic}

We will focus on a particular multi-sorted first-order logic
which we call
\emph{quantifier-sorted logic}.
In quantifier-sorted logic, there are two sorts,
denoted by $u$ and $e$, which abbreviate 
\emph{universal} and \emph{existential}.
In short, each universally quantified variable must have
sort $u$, and 
each existentially quantified variable must have sort $e$.
So formally, by a \emph{quantifier-sorted formula},
we mean a formula over a signature
of the form $(\sigma, \{ u, e \})$,
where in the formula, 
each instance $\forall y$ of universal quantification
has $s(y) = u$,
and each instance $\exists x$ of existential quantification
has $s(x) = e$.
We will focus on \emph{positive quantifier-sorted formulas},
which are those quantifier-sorted formulas that can be built from
atoms, conjunction, disjunction, universal quantification,
and existential quantification 
(that is, formulas without negation).
By a \emph{quantifier-sorted structure}, we refer to
a structure on a signature of the form $(\sigma, \{ u, e \})$.

For the rest of this section, we generally assume that the formulas and structures
under discussion are quantifier-sorted; nonetheless, we sometimes make this explicit for emphasis.

When $\phi$ is a prenex quantifier-sorted formula, we use
$X^{\phi}$ 
to denote the set of variables having sort $e$
that occur in $\phi$,
and we use $Y^{\phi}$
to denote the set of variables having sort $u$
that occur in $\phi$.
When $x \in X^{\phi}$,
we use $Y^{\phi}_{<x}$ to denote the set of 
variables in $Y^{\phi}$ that occur before $x$
in the quantifier prefix of $\phi$.

We will make use of the following 
well-known characterization
of satisfaction.
Let $\phi$ be a prenex sentence.
A \emph{Skolem family} for $(\phi,\relb)$ is a family 
of maps 
$\tau = (\tau_x: [Y^{\phi}_{<x} \to B_u] \to B_e)_{x \in X^{\phi}}$
such that for each $f: Y^{\phi} \to B_u$,
the following holds:
$\relb, [f,\tau] \models \matrix(\phi)$,
where
$[f, \tau]: (Y^{\phi} \cup X^{\phi}) \to B$
is
the extension 
of $f$
that sends each $x \in X^{\phi}$ to
$\tau_x(f \restr Y^{\phi}_{<x})$.

\begin{prop}
Let $\phi$ be a prenex quantifier-sorted sentence.
It holds that
$\relb \models \phi$ iff there exists
a Skolem family for $(\phi,\relb)$.
\end{prop}

When $\relb$ and $\relc$ are similar quantifier-sorted structures,
we define a \emph{$\forall$-surjective homomorphism}
from $\relb$ to $\relc$ to be a homomorphism $h$ from $\relb$ to $\relc$
such that $h(B_u) = C_u$.
The following theorem is a straightforwardly proved
variant of the known fact
that the models of any positive sentence
 in usual (one-sorted)
first-order logic are closed under surjective
homomorphism.

\begin{theorem}
\label{thm:models-closed-under-forall-surj-hom}
Let $\relb$, $\relc$ be similar quantifier-sorted structures.
If there exists a $\forall$-surjective homomorphism
from $\relb$ to $\relc$,
then for each quantifier-sorted positive sentence $\phi$ such that
$\relb \models \phi$, it holds that $\relc \models \phi$.
\end{theorem}

\begin{proof}
Let $h$ be a $\forall$-surjective homomorphism
from $\relb$ to $\relc$.
We prove that for any quantifier-sorted positive formula
$\psi$ and for any assignment $f$,
it holds that
$\relb, f \models \psi$ implies $\relc, h(f) \models \psi$.
We prove this by induction on the structure of $\psi$.

When $\psi$ is an atom, the claim follows immediately
from the assumption that $h$ is a homomorphism
from $\relb$ to $\relc$.
When $\psi$ is a conjunction or disjunction,
the claim follows immediately by induction.

Suppose that $\psi$ has the form $\exists x \psi'$.
We have that
$\relb, f \models \exists x \psi'$
implies
that there exists $b \in B_e$
such that $\relb, f[x \to b] \models \psi'$;
by induction, this implies that
$\relc, h(f[x \to b]) \models \psi'$.
Since $h(f[x \to b]) = (h(f))[x \to h(b)]$,
we obtain that $\relc, h(f) \models \psi$.

Suppose that $\psi$ has the form $\forall y \psi'$.
We have that
$\relb, f \models \forall y \psi'$
implies
that for each $b \in B_u$,
it holds that $\relb, f[y \to b] \models \psi'$.
We have $h(f[y \to b]) = (h(f))[y \to h(b)]$.
By induction, we obtain that for each $b \in B_u$,
it holds that $\relc, (h(f))[y \to h(b)] \models \psi'$.
Since $h$ is $\forall$-surjective,
we obtain that for each $c \in C_u$,
it holds that $\relc, (h(f))[y \to c] \models \psi'$.
We thus conclude that $\relc, h(f) \models \psi$.
\end{proof}

\begin{remark} (On multiple sorts)
\label{remark:multiple-sorts}
A natural generalization of quantifier-sorted
logic is a logic where, in place of two sorts,
multiple sorts are permitted, 
each sort is designated as being of either universal
or existential type,
and 
each instance $Qv$ of quantification
has that $s(v)$ is of the type corresponding to $Q$.
The theory and the positive complexity results
obtained in this section can be straightforwardly extended
to this more general logic; 
we prove them for quantifier-sorted logic
primarily to reduce the intensity of required notation.

In fact, for the logics considered in 
Section~\ref{subsect:one-alternation},
the generalization to the setting of multiple sorts
can be obtained rather directly
from the quantifier-sorted case,
as follows.  To check if $\phi$ entails $\psi$,
in the case that these sentences come from
the more general logic,
perform the following.
For each sort $s$ of existential type, introduce
a unary symbol $V_s$ of arity $e$,
and for each sort $s$ of universal type,
introduce a unary symbol $W_s$ of arity $u$.
Then, for each of the sentences $\phi$ and $\psi$,
obtain new sentences $\phi'$ and $\psi'$
as follows:
replace each formula 
$\exists x \theta$ 
beginning with 
existential quantification 
with $\exists x (V_{s(x)} \wedge \theta)$,
where $x$ has sort $e$,
and replace each formula
$\forall y \theta$
beginning with universal quantification
with $\forall y (W_{s(y)} \vee \theta)$.
After replacement, existential quantification
of a variable $x$ is effectively performed
over the interpretation of $V_{s(x)}$,
and universal quantification
of a variable $y$ is effectively performed
over the interpretation of $W_{s(y)}$.
Thus, $\phi$ entails $\psi$ if and only if 
$\phi'$ entails $\psi'$.
\end{remark}

\subsection{Selfish models}
\label{subsect:selfish-models}

Let us say that a quantifier-sorted sentence $\phi$
is \emph{normal} if it is positive, prenex,
and $\matrix(\phi)$ has the form
$\phi_1 \vee \cdots \vee \phi_d$ where
each $\phi_i$ is a conjunction of atoms.
Observe that each positive quantifier-sorted sentence
is logically equivalent to a normal quantifier-sorted sentence;
we focus on such normal sentences in this subsection.

Relative to a normal sentence $\phi$,
we now define sets of structures 
$\fancya^{\phi,Z}$
that will be shown
to be models of $\phi$.
These structures will be used to exhibit the
selfish models property. 

\subsubsection*{Definition of $\fancya^{\phi,Z}$}

Let $\phi$ be a normal quantifier-sorted sentence
over signature $(\sigma, \{ u, e \})$, 
and
let $Z$ be a non-empty set.
We next define a set 
$\fancya^{\phi,Z}$ of structures.
For each family $(M_f)_{f: Y^{\phi} \to Z}$
where each $M_f$ is a value in $\{ 1, \ldots, d \}$,
there is a structure 
$\rela^{(M_f)}$ in $\fancya^{\phi,Z}$,
defined as follows.
The universe of this structure is defined by
$$A^{(M_f)}_u = Z,
\hspace{4pt}
A^{(M_f)}_e = 
\{ x^g ~|~ x \in X^{\phi}, g: Y^{\phi}_{<x} \to Z \}.$$
In order to define the relations of $\rela^{(M_f)}$,
we introduce the following general notation:
for any map $g: Y^{\phi} \to S$, where $S$ is any set, we use 
$\hat{g}$
to denote the extension of $g$
that maps each $x \in X^{\phi}$ to
$x^{g \restr Y^{\phi}_{<x}}$.
For each relation symbol $R \in \sigma$,
define
$R^{\rela^{(M_f)}}$
as
$$
\{ (\hat{g}(v_1), \ldots, \hat{g}(v_k)) ~|~ 
       g: Y^{\phi} \to Z, 
       \textup{$R(v_1, \ldots, v_k)$ is in $\phi_{M_g}$} \}.$$

For any fixed $\phi$ as above,
when $Z$ is finite, 
we have that
the number of families $(M_f)_{f: Y^{\phi} \to Z}$
is finite,
and also that
for any particular family $(M_f)$,
both of the sets 
$A^{(M_f)}_u$
and
$A^{(M_f)}_e$
are finite.  We thus obtain the following.

\begin{prop}
When $\phi$ is a normal quantifier-sorted sentence,
and $Z$ is a non-empty finite set,
the set $\fancya^{\phi,Z}$ of structures
is finite, and each structure therein is finite.
\end{prop}

We now give examples concerning 
the contents of sets of the form
$\fancya^{\phi,Z}$.
We will consider normal sentences $\phi$
with $Y^{\phi} = \{ y_1, y_2 \}$
and the case where $Z = \{ z_1, z_2 \}$.
For notational convenience,
for $i, j \in \{ 1, 2 \}$,
we will use $ij$ to denote
the map
$g: \{ y_1, y_2 \} \to \{ z_1, z_2 \}$
such that $g(y_1) = z_i$ and $g(y_2) = z_j$.

\begin{example}
Consider the normal sentence
$$\phi = 
\forall y_1 \forall y_2 \exists x (E(y_1,x) \wedge F(y_2,x)).$$
and $Z = \{ z_1, z_2 \}$.
In this case, $\matrix(\phi)$ does not contain
any disjunction, so $d = 1$
and so the set $\fancya^{\phi,Z}$
contains a single structure; let us denote this
structure by $\rela$.
We have $A_u = \{ z_1, z_2 \}$
and 
$A_e = \{ x^{11}, x^{12}, x^{21}, x^{22} \}$.
In this case, each of the 
relations $E^{\rela}$, $F^{\rela}$ 
contains a tuple for each map
$g: \{ y_1, y_2 \} \to \{ z_1, z_2 \}$.
In particular, 
it holds that
$$E^{\rela} = \{ (y_1,x^{11}), (y_1,x^{12}),
(y_2,x^{21}), (y_2,x^{22}) \},$$
and that
$$F^{\rela} = \{ (y_1,x^{11}), (y_2,x^{12}),
(y_1,x^{21}), (y_2,x^{22}) \}.$$
\end{example}

In the next example, disjunction is used.

\begin{example}
Consider next the normal sentence
$$\phi = 
\forall y_1 \forall y_2 \exists x (E(y_1,x) \vee F(y_2,x))$$
and $Z = \{ z_1, z_2 \}$.
In this case, $\matrix(\phi)$ has the form
$\phi_1 \vee \phi_2$
where $\phi_1 = E(y_1,x)$ and $\phi_2 = F(y_2,x)$,
and we have $d = 2$.
In $\rela^{\phi,Z}$,
there is a structure $\rela^{(M_f)}$
for each family $(M_f)_{f: Y^{\phi} \to Z}$.
There are $4$ maps $f: Y^{\phi} \to Z$,
and thus $2^4 = 16$ many families.
Let us consider the particular family given by
$M_{11} = 1$, $M_{12} = 2$, $M_{21} = 2$, $M_{22} = 1$.
To determine $E^{\rela^{(M_f)}}$,
observe that $E(y_1,x)$ is the only atom over $E$
appearing in $\phi$,
and that it appears in $\phi_1$.
Since $M_g = 1$ when $g = 11$ or $g = 22$,
we have
$E^{\rela^{(M_f)}} = \{ (y_1, x^{11}), (y^2, x^{22}) \}$.
Similarly, towards determining
$F^{\rela^{(M_f)}}$,
we have that $F(y_2,x)$ is the only atom over $F$
appearing in $\phi$,
and that it appears in $\phi_2$.
We have $M_g = 2$ when $g = 12$ or $g = 21$,
and so we have
$F^{\rela^{(M_f)}} = \{ (y_2, x^{12}), (y_1,x^{21}) \}$.
\end{example}

\subsubsection*{Properties of $\fancya^{\phi,Z}$}

We now present the main properties of
the sets $\fancya^{\phi,Z}$ of structures
that make them suitable for establishing
the selfish models property.
\emph{In the results that follow
in the rest of this subsection, 
we assume throughout that
$\phi$ is a normal quantifier-sorted sentence,
and that $Z$ is a non-empty set.}

We first verify that the structures in $\fancya^{\phi,Z}$
are all models of $\phi$.

\begin{theorem}
\label{thm:confirm-selfish}
For each structure $\rela^{(M_f)} \in \fancya^{\phi,Z}$,
it holds that $\rela^{(M_f)} \models \phi$.
\end{theorem}

\begin{proof}
We define a Skolem family for $(\phi, \rela^{(M_f)})$.
For each $x \in X^{\phi}$, 
and each $h: Y^{\phi}_{<x} \to B_u$,
define $\tau_x(h) = x^h$.
For any map $g: Y^{\phi} \to Z$,
we claim that $[g,\tau] = \hat{g}$.
Clearly, these two maps agree on $Y^{\phi}$.
For each $x \in X^{\phi}$,
we have $[g,\tau](x) 
= \tau_x(g \restr Y^{\phi}_{<x})
= x^{g \restr Y^{\phi}_{<x}}
= \hat{g}(x)$.
By definition of the relations of
$\rela^{(M_f)}$,
it holds that 
$\rela^{(M_f)}, \hat{g} \models \alpha$,
for each atom $\alpha$ appearing in $\phi_{M_g}$.
It follows that
$\rela^{(M_f)}, \hat{g} \models \phi_{M_g}$,
and hence that
$\rela^{(M_f)}, \hat{g} \models \matrix(\phi)$.
\end{proof}

We next identify a connection between
being a model of $\phi$ and receiving
a homomorphism from a member of $\fancya^{\phi,Z}$.

\begin{theorem}
\label{thm:extension-to-homomorphism}
Assume that $\relb$ is a structure, and that $\relb \models \phi$.
For each map $h: Z \to B_u$,
there exists a structure $\rela^{(M_f)} \in \fancya^{\phi,Z}$
such that $h$ can be extended to 
a homomorphism $h^+$ from $\rela^{(M_f)}$ to $\relb$. 
\end{theorem}

\begin{proof}
Let $(\tau_x)_{x \in X^{\phi}}$
be a Skolem family for $(\phi,\relb)$.
For each $g: Y^{\phi} \to Z$, it holds that 
$\relb, [h(g),\tau] \models \matrix(\phi)$,
and hence we obtain that there exists a value $i \in \{ 1, \ldots, d \}$
such that $\relb,[h(g),\tau] \models \phi_i$;
define $M_g$ to be such a value $i$.
We thus have that,
for each $g: Y^{\phi} \to Z$, it holds that 
$\relb,[h(g),\tau] \models \phi_{M_g}$.

Let us next define the extension $h^+$ of $h$.
Let $x \in X^{\phi}$ and let $g: Y^{\phi}_{<x} \to Z$
be any map; define $h^+(x^g)$ to be
$\tau_x$ applied to the map $h(g)$, that is,
$h^+(x^g) = \tau_x(h(g))$.

We claim that $h^+$ is a homomorphism
from $\rela^{(M_g)}$ to $\relb$.
Let $R$ be any relation symbol.
Consider any tuple in $R^{\rela^{(M_g)}}$;
it has the form
$(\hat{g}(v_1), \ldots, \hat{g}(v_k))$
where $g: Y^{\phi} \to Z$ is a map 
and where $R(v_1, \ldots, v_k)$ is in $\phi_{M_g}$.
We need to show that the tuple
$(h^+(\hat{g}(v_1)), \ldots, h^+(\hat{g}(v_k)))$
is an element of $R^{\relb}$.
We argue that the map $h^+(g)$ is equal to $[h(g),\tau]$.
In the case that $v$ is a variable of sort $u$,
we have $h^+(\hat{g}(v)) = h^+(g(v)) = h(g(v)) = [h(g),\tau](v)$;
in the case that $v$ is a variable of sort $e$,
we have $h^+(\hat{g}(v)) = h^+(v^{g \restr Y_{<x}})
= \tau_v(h(g)) = [h(g),\tau](v)$.
As we previously established that 
$\relb,[h(g),\tau] \models \phi_{M_g}$,
we have 
$\relb,[h(g),\tau] \models R(v_1,\ldots,v_k)$
and thus we have that
$\relb,h^+(\hat{g}) \models R(v_1,\ldots,v_k)$;
from this,
we may infer that 
the tuple $(h^+(\hat{g}(v_1)), \ldots, h^+(\hat{g}(v_k)))$
is an element of $R^{\relb}$.  This establishes the claim.
\end{proof}

\begin{corollary}
\label{cor:forall-surjective}
Assume that $\relb$ is a structure, and that $\relb \models \phi$.
If there exists a surjective map from $Z$ to $B_u$,
then 
there exists a 
structure $\rela \in \fancya^{\phi,Z}$
such that there is a
$\forall$-surjective homomorphism from 
$\rela$ to $\relb$.
\end{corollary}

\begin{proof}
Let $h: Z \to B_u$ be surjective.
Then, apply Theorem~\ref{thm:extension-to-homomorphism}
to $h$; the resulting structure $\rela^{(M_f)}$
is the desired structure $\rela$,
and the resulting homomorphism $h^+$
is a $\forall$-surjective homomorphism from $\rela$ to $\relb$.
\end{proof}

By making use of the above results, we may 
now give a characterization of the models of
a quantifier-sorted sentence $\phi$.

\begin{theorem}
\label{thm:models-of-quantifier-sorted}
Let $\phi$ be a normal quantifier-sorted sentence.
For any quantifier-sorted structure $\relb$,
it holds that $\relb \models \phi$
if and only if
there exist a non-empty set $Z$ and 
a structure $\rela \in \fancya^{\phi,Z}$
such that there is a $\forall$-surjective homomorphism
from $\rela$ to $\relb$.
\end{theorem}

\begin{proof}
We first prove the forward direction.
Set $Z = B_u$.  Then, the identity map is a 
surjective map from $Z$ to $B_u$;
the result follows
from Corollary~\ref{cor:forall-surjective}.

We next prove the backward direction.
Suppose that there exist a set $Z$ and a structure $\rela$
as described.  
Since $\rela \in \fancya^{\phi,Z}$,
by Theorem~\ref{thm:confirm-selfish},
we have $\rela \models \phi$.
By hypothesis, there is a $\forall$-surjective
homomorphism from $\rela$ to $\relb$; by 
Theorem~\ref{thm:models-closed-under-forall-surj-hom},
we obtain $\relb \models \phi$.
\end{proof}

This allows us to give a characterization of entailment
for positive quantifier-sorted sentences.

\begin{theorem}
\label{thm:characterization-of-entailment}
Let $\phi$ be a normal quantifier-sorted sentence,
and let $\psi$ be a quantifier-sorted positive sentence.
It holds that $\phi$ entails $\psi$
if and only if, for every non-empty set $Z$
and every structure $\relb \in \fancya^{\phi,Z}$,
it holds that $\relb \models \psi$.
\end{theorem}

\begin{proof}
The forward direction is immediate from
Theorem~\ref{thm:confirm-selfish}.
For the backward direction, suppose that
$\relc \models \phi$.
It follows from 
Theorem~\ref{thm:models-of-quantifier-sorted}
that there exists a set $Z$
and a structure $\relb \in \fancya^{\phi,Z}$
such that there is a $\forall$-surjective homomorphism
from $\relb$ to $\relc$.
By hypothesis, it holds that $\relb \models \psi$.
From this, it follows from
Theorem~\ref{thm:models-closed-under-forall-surj-hom}
that $\relc \models \psi$.
\end{proof}

\subsection{Quantified conjunctive queries on the left}
\label{subsect:qcq-on-left}

We say that a formula is \emph{quantified conjunctive}
if it is built from atoms, conjunction,
universal quantification, and existential quantification;
that is, if negation and disjunction are not used.
We use $\qcqqs$ to denote the class of all quantifier-sorted quantified conjunctive sentences,
and we use $\pfoqs$ to denote the class of all
positive quantifier-sorted sentences.
In this subsection, we establish a characterization of entailment
for $(\qcqqs,\pfoqs)$,
and we use this characterization to show the selfish models property and
an upper bound on the complexity of entailment.

Let $\phi$ be a normal quantified conjunctive sentence.
Since disjunction is not used in $\phi$,
there is, for each set $Z$,
only one family $(M_f)$ of the form described 
at the beginning of
Section~\ref{subsect:selfish-models};
thus, there is a unique structure in 
$\fancya^{\phi,Z}$.
Throughout this section, we denote this unique structure
by $\rela^{\phi,Z}$, and its universe
by $A^{\phi,Z}$.

In the following proposition and throughout this subsection,
we will use the following convention.  
Suppose that $\rela$ is a structure of the form
$\rela^{\phi,Z}$.
When $x^g$ is an element of $A_e$
and $h: Z \to Z'$ is a mapping defined on $Z$,
we extend the action of $h$ so that
$h(x^g)$ is defined as $x^{h(g)}$.

The following proposition is immediate from the definitions.

\begin{prop}
\label{prop:hom-between-selfish}
Let $Z$, $Z'$ be sets where $Z'$ is non-empty.
For any map $h: Z \to Z'$, it holds that
$h$ is a homomorphism from 
$\rela^{\phi,Z}$ to
$\rela^{\phi,Z'}$.
\end{prop}

When $W$ is a finite set of variables, we use 
$\numu(W)$ to denote the number of variables in $W$
that have sort $u$, and respectively
$\nume(W)$ to denote the number of variables in $W$
that have sort $e$.
When $Z$ is a set and $\phi$ is a quantified conjunctive
formula,
we say that a positive quantifier-sorted formula $\psi$
is \emph{well-behaved} with respect to $(Z, \phi)$
if for every subformula $\psi'$ of $\psi$,
it holds that
$Z$ contains at least  $\numu(\free(\psi'))
+ \nume(\free(\psi')) \cdot \numu(\free(\matrix(\phi)))$
many elements.

We next present a theorem that is a generalization 
of Proposition~\ref{prop:hom-between-selfish}.
It shows essentially that an assignment satisfying a well-behaved formula over $\rela^{\phi,Z}$,
when mapped under $h$, yields an assignment satisfying the same formula over $\rela^{\phi,Z'}$.

\begin{theorem}
\label{thm:endo-of-selfish-struct}
Let $Z$, $Z'$ be non-empty sets.
Suppose that 
$\phi$ is a normal quantified conjunctive sentence,
and that 
$\psi$ is a positive quantifier-sorted formula
that is well-behaved with respect to $(Z,\phi)$.
For any assignment $f$ defined on $\free(\psi)$
and any map $h: Z \to Z'$,
if   $\rela^{\phi,Z},    f  \models \psi$, 
then $\rela^{\phi,Z'}, h(f) \models \psi$.
\end{theorem}

Let us define a mapping $\appears$ defined on the 
universe $A^{\phi,Z}$
of $\rela^{\phi,Z}$, as follows.
Define $\appears(z) = \{ z \}$ for each $z \in Z$,
and $\appears(x^g) = \image(g)$.
When $f$ is a mapping from a set of variables $V$
to the universe $A^{\phi,Z}$,
let us define $\appears(f)$ as
$\cup_{v \in V} \appears(f(v))$.

\begin{proof}
This is proved by induction on the structure of $\psi$.
Suppose that
$\rela^{\phi,Z},    f  \models \psi$.
In the case that $\psi$ is an atomic formula,
the result is immediate from 
Proposition~\ref{prop:hom-between-selfish}.
In the case that $\psi$ is a disjunction or conjunction,
the result follows directly by induction.

In the case that $\psi$ has the form $\exists v \psi'$,
we argue as follows.
There exists $a \in A^{\phi,Z}_e$ such that
$\rela^{\phi,Z},    f[v \to a]  \models \psi'$,
implying that
$\rela^{\phi,Z'},    h(f[v \to a])  \models \psi'$,
from which we conclude that
$\rela^{\phi,Z'},    h(f)  \models \psi$.

In the case that $\psi$ has the form $\forall v \psi'$,
we argue as follows.
In the case that $v \notin \free(\psi')$,
the result follows directly by induction,
since then $\psi$ and $\psi'$ are logically equivalent;
so, let us assume that $v \in \free(\psi')$.
We further assume that the domain of $f$
is $\free(\psi)$.
Let us bound $|\appears(f)|$;
observe that each universal variable in $\free(\psi)$
contributes at most $1$ to this value,
and that each existential variable in $\free(\psi)$
contributes at most $\numu(\free(\matrix(\phi)))$ to this value.
Since $\free(\psi')$ has a universal variable, namely $v$,
that does not occur in $\free(\psi)$,
we thus have $|\appears(f)| <
\numu(\free(\psi')) + \nume(\free(\psi')) \cdot 
\numu(\free(\phi))
\leq |Z|$.
By the bound $|\appears(f)| < |Z|$, 
there exists a value $z \in Z$
such that $z \notin \appears(f)$.
Let $z \in Z'$ be arbitrary.
Define $h^{-}$ to be equal to $h[z \to z']$.
It is then clear that $h^{-}(f[v \to z])$ maps $v$ to $z'$,
and is elsewhere equal to $h(f)$.
We have 
$\rela^{\phi,Z}, f[v \to z] \models \psi'$;
by induction, it follows that
$\rela^{\phi,Z'}, h^{-}(f[v \to z]) \models \psi'$
which is equivalent to 
$\rela^{\phi,Z'}, (h(f))[v \to z'] \models \psi'$.
Since $z'$ was taken to be arbitrary, it follows that
$\rela^{\phi,Z'}, h(f) \models \forall v \psi'$.
\end{proof}

Let $f: \{ v_1, \ldots, v_n \} \to A^{\phi,Z}$
be a mapping from a set of variables to 
a universe $A^{\phi,Z}$,
and let $P = Q_1 v_1 \ldots Q_n v_n$
be a quantifier prefix on that set of variables.
We say that $f$ is a $\forall$-fresh assignment
with respect to $P$ when
for each $i \in \{ 1, \ldots, n \}$, if $v_i$
is a variable of sort $u$,
then 
$v_i \notin \appears(f \restr \{ v_1, \ldots, v_{i-1} \})$.
Roughly speaking, this means that
if one inspects the value $f(v_1), f(v_2), \ldots$
one by one, whenever $v_i$ is of the universal sort,
its value $f(v_i)$ is fresh in the sense that it
has not been seen before.

The following theorem shows that, relative to a selfish model $\rela^{\phi,Z}$,
the truth of a positive sentence $\psi$ which begins with a sequence of quantification
is implied by the existence of a $\forall$-fresh assignment
that satisfies the portion of the sentence following the quantification.

\begin{theorem}
\label{thm:fresh-assignment-gives-truth}
Let $\phi$ be a normal quantified conjunctive sentence.
Suppose that $\psi$ is a positive quantifier-sorted sentence that the form
$$Q_1 v_1 \ldots Q_n v_n \psi',$$
that is, $\psi$ begins with the quantification of $n$ variables;
and, that $Z$ is a set such that $\psi$ is 
well-behaved with respect to $(Z,\phi)$.
If $f: \{ v_1, \ldots, v_n \} \to A^{\phi,Z}$
is a $\forall$-fresh assignment with respect to the prefix 
$Q_1 v_1 \ldots Q_n v_n$
such that $\rela^{\phi,Z}, f \models \psi'$,
then it holds that $\rela^{\phi,Z} \models \psi$.
\end{theorem}

\begin{proof}
We prove this by induction on $n$.
When $n=0$, the theorem holds trivially,
so suppose that $n > 0$.
Set
$f^-$ equal to $f \restr \{ v_1, \ldots, v_{n-1} \}$;
observe 
that $f^-$ is a $\forall$-fresh assignment
with respect to $Q_1 v_1 \ldots Q_{n-1} v_{n-1}$.

If $Q_n = \exists$, then 
it holds that $\rela^{\phi,Z}, f^- \models Q_n v_n \psi'$,
so by induction, we obtain $\rela^{\phi,Z} \models \psi$.

If $Q_n = \forall$,
then we claim that for any $z \in Z$,
it holds that $\rela^{\phi,Z}, f[v_n \to z] \models \psi'$.
Let $z \in Z$ be arbitrary.
Let $h: Z \to Z$ the map that sends $f(v_n)$ to $z$,
and fixes all other elements in $Z$.
By 
Theorem~\ref{thm:endo-of-selfish-struct},
it holds that
$\rela^{\phi,Z}, h(f[v_n \to z]) \models \psi'$.
Due to $f$ being $\forall$-fresh,
it holds that $h(f[v_n \to z]) = (h(f))[v_n \to z]$,
and so we obtain
$\rela^{\phi,Z}, (h(f))[v_n \to z] \models \psi'$.
Since $h(f^-) = f$, it follows that
$\rela^{\phi,Z}, f \models \forall v_n \psi'$.
By induction, we obtain
$\rela^{\phi,Z} \models \psi$.
\end{proof}

We can now give a characterization of entailment for the logics under study.

\begin{theorem}
\label{thm:qcq-fresh-characterization}
Let $\phi$ be a normal quantified conjunctive sentence,
and let 
$$\psi = Q_1 v_1 \ldots Q_n v_n \psi'$$
be a positive quantifier-sorted sentence
in prenex form, where $\psi'$ denotes the matrix of $\psi$.
Let $Z$ be a finite set of size at least
$$\numu(\free(\psi')) + \nume(\free(\psi')) \cdot 
\numu(\free(\matrix(\phi))).$$
The following are equivalent:
\begin{enumerate}

\item $\phi$ entails $\psi$.

\item $\rela^{\phi,Z} \models \psi$.

\item There exists a $\forall$-fresh 
assignment $f$ with respect to 
the prefix $Q_1 v_1 \ldots Q_n v_n$
such that
$\rela^{\phi,Z}, f \models \matrix(\psi)$.

\end{enumerate}
\end{theorem}

\begin{proof}
(1) implies (2) is immediate.  
(2) implies (3) follows directly from the
semantics of $\psi$ and the assumption on 
the size of $Z$.
We argue that (3) implies (1) as follows.

By the choice of size of $Z$ and the assumption that $\psi$
is in prenex form, it follows that $\psi$ is well-behaved
with respect to $(Z,\phi)$.
It follows by Theorem~\ref{thm:fresh-assignment-gives-truth}
that
$\rela^{\phi,Z} \models \psi$.
Let $Z'$ be any set.  
Then, Theorem~\ref{thm:endo-of-selfish-struct}
implies that
$\rela^{\phi,Z'} \models \psi$.
Since $Z'$ was arbitrary, we conclude
by Theorem~\ref{thm:characterization-of-entailment}
that $\phi$ entails $\psi$.
\end{proof}

Using the previous characterization theorem, we can establish the selfish models property
and present a complexity upper bound.

\begin{theorem}
The pair of logics 
$(\qcqqs,\pfoqs)$ 
has the selfish models property via $(\P,\NP)$,
and each of the problems 
$$\entail(\qcqqs,\pfoqs), 
\finentail(\qcqqs,\pfoqs)$$ 
is $\NP$-complete.
\end{theorem}

\begin{proof}
We first show that the pair of logics has the selfish models property.
Let $p$ be the polynomial-time computable function
defined by $p(\psi) = |\free(\matrix(\psi))|$; here, we assume that $\psi$
is prenex, and that the given quantity is represented in unary.
When $\phi$ is a normal quantified conjunctive sentence,
let $s(\phi,m)$ be defined as $\{ \rela^{\phi,Z_k} \}$ where $Z_k$ is a finite set of size 
$m * \numu(\free(\matrix(\phi)))$.
However, as the only structures that will ever be used to establish the selfish models property
are of the form $\rela^{\phi,Z_k}$ for various $\phi$ and various values of $k$,
we represent such a structure succinctly, as a pair $(\phi,k)$.
The pair of logics has the selfish model property with respect to $(s,p)$,
since $\rela^{\phi,Z_k}$ is a model of $\phi$ (Theorem~\ref{thm:confirm-selfish}),
and $\rela^{\phi,Z_k} \models \psi$ implies that $\phi$ entails $\psi$.

We now argue that the pair of logics has the selfish models property via $(\P,\NP)$.
The machine $M$ can be taken to be a $\P$-machine which, when run on $(\phi,\psi)$,
computes the structure $\rela$ in $s(\phi,m)$ in the succinct representation,
and then calls the oracle on $(\rela,\psi)$.  Checking whether or not $\rela \models \psi$
can be performed in $\NP$ by using the characterization in 
Theorem~\ref{thm:qcq-fresh-characterization} in terms of $\forall$-fresh assignments:
an assignment can be guessed, and it can be checked that it is $\forall$-fresh
and that it satisfies $\matrix(\psi)$.
The complexity upper bounds claimed thus follow from Proposition~\ref{prop:smp-complexity};
the lower bound of $\NP$-hardness follows from the $\NP$-hardness of $\entail(\cq,\cq)$
in the one-sorted setting.
\end{proof}

\subsection{One alternation}
\label{subsect:one-alternation}

We now study positive sentences with one alternation;
in particular,
let us use
$\pitwopfoqs$ to denote the class of 
prenex sentences in $\pfoqs$ having a $\Pi_2$ quantifier prefix.
We consider containment of positive sentences in sentences from $\pitwopfoqs$.
We first establish the first version of the selfish models property, and then perform
a complexity analysis.

\begin{theorem}
\label{thm:one-alternation-characterization}
Let $\phi$ be a normal quantifier-sorted sentence, 
let $\psi \in \pitwopfoqs$,
and let $n$ denote the number of universally quantified
variables in $\psi$.
Let $Z_n$ be a set of size $n$; if for each 
$\relb \in \fancya^{\phi, Z_n}$ it holds that
$\relb \models \psi$, then $\phi$ entails $\psi$.
\end{theorem}

\begin{proof}
Let $Z$ be an arbitrary set of size at least $n$, and let
$\rela^{(M_f)}$ be any element of $\fancya^{\phi,Z}$.
By Theorem~\ref{thm:characterization-of-entailment},
it suffices to prove that $\rela^{(M_f)} \models \psi$.
Let $h: Y^{\psi} \to Z$ be any map.
We want to show that $h$ has an extension
$h^+: (Y^{\psi} \cup X^{\psi}) \to A^{(M_f)}$
such that $\rela^{(M_f)}, h^+ \models \matrix(\psi)$.

Let $Z' \subseteq Z$ be a set of size $n$ such that
$h(Y^{\psi}) \subseteq Z'$.
Define $(M'_g)_{g: Y^{\phi} \to Z'}$
to be the natural subfamily of $(M_f)_{f: Y^{\phi} \to Z}$
such that for any $g: Y^{\phi} \to Z'$,
it holds that $M'_g = M_f$, where
$f: Y^{\phi} \to Z$ is the map that agrees with $g$ at all points
(that is, the map $f$ such that, 
for all $y \in Y^{\phi}$, it holds that $f(y) = g(y)$).

Since $Z'$ and $Z_n$ have the same size,
the structure $\rela^{(M'_g)}$ is isomorphic to a structure
in $\fancya^{\phi,Z_n}$;
so by assumption, it holds that 
$\rela^{(M'_g)} \models \psi$.
Thus, $h$ (viewed as a mapping from $Y^{\phi}$
to $Z'$)
has an extension 
$h^+: (Y^{\psi} \cup X^{\psi}) \to A^{(M'_g)}$ such that
$\rela^{(M'_g)}, h^+ \models \matrix(\psi)$.
But, it is immediate from the definitions of the structures
$\rela^{(M_f)}$ and $\rela^{(M'_g)}$ that
$\rela^{(M'_g)}$ is a substructure of $\rela^{(M_f)}$.
We thus conclude that $\rela^{(M_f)}, h^+ \models \matrix(\psi)$,
as desired.
\end{proof}

\begin{theorem}
\label{thm:one-alternation-sp}
Let $p$ be the mapping where, for each $\psi \in \pitwopfoqs$,
it holds that $p(\psi)$ is equal to the number of universally quantified variables in $\psi$.
There exists a mapping $s$ where, for each $\phi \in \pfoqs$ and $n \geq 0$,
it holds that $s(\phi,n) = \fancya^{\phi',Z_n}$, where $Z_n$ is a set of size $n$,
and $\phi'$ is a normal sentence which is logically equivalent to $\phi$; and,
where
the pair $(\pfoqs,\pitwopfoqs)$ has the selfish models property with respect to $(s,p)$.
\end{theorem}

\begin{proof}
From Theorem~\ref{thm:one-alternation-characterization},
we obtain that 
any $s$ that both is defined as stated and is computable,
along with the given $p$,
satisfy Definition~\ref{def:smp}.
It only needs to be argued that there exists such an $s$ that is computable.
Given $\phi \in \pfoqs$, a normal sentence which is logically equivalent to $\phi$
can be obtained by converting $\phi$ to prenex form, and then processing the matrix
so that disjunction is on the outside, by using the translation given in
Example~\ref{ex:epq-epq}.
\end{proof}

\begin{theorem}
The pair $(\pfoqs,\pitwopfoqs)$ of logics has the selfish models property 
via $(\coNEXP, \Pi_2^p)$.
We have that
the problem
$\entail(\pfoqs,\pitwopfoqs)$ as well as the problem $\finentail(\pfoqs,\pitwopfoqs)$
are in $\coNEXP^{\NP}$.
\end{theorem}

\begin{proof}
We argue that the conditions of Definition~\ref{def:smp-complexity} are met
by the functions $(s,p)$ given in the statement and proof of Theorem~\ref{thm:one-alternation-sp}.
To give the machine $M$ and to describe the language $L'$,
we use a succinct representation of the structures in $s(\phi,n)$.
To specify such a structure, we need to provide $\phi$ and a family $(M_f)_{f:Y^{\phi} \to Z_n}$;
the family is presented by giving, for each map $f: Y^{\phi} \to Z_n$,
a disjunct in $D(\matrix(\phi))$, 
where $D(\cdot)$ is the operator from
Example~\ref{ex:epq-epq}.  That is, we specify the disjuncts directly, as opposed to 
associating them with natural numbers.
The machine $M$ is an $\wedge$-oracle $\coNEXP$-machine that
conondeterministically guesses an element $\relb$ of $s(\phi,n)$ by 
enumerating each map $f: Y^{\phi} \to Z_n$, guessing a disjunct
in $D(\matrix(\phi))$ using the procedure in Example~\ref{ex:epq-epq-complexity},
and writing down the map $f$ along with the guessed disjunct; 
after $\relb$ has been guessed, the oracle is called on $(\relb,\psi)$,
and the run accepts if and only if the oracle accepts.
Each disjunct requires polynomial time to guess, and the number of maps can be bounded by 
$2^q$ for a polynomial $q$ in the the input size $|(\phi,\psi)|$; thus,
the guessing of $\relb$ can be performed in conondeterministic exponential time,
that is, by a $\coNEXP$ machine.
We have $\coNEXP^{\wedge \Pi_2^p} \subseteq \coNEXP^{\wedge \NP} \subseteq \coNEXP^{\NP}$,
and thus obtain the complexity bounds on the two given problems
from Proposition~\ref{prop:smp-complexity}.
\end{proof}

\paragraph*{Acknowledgements.} The author
thanks all of those with whom he has discussed the topics of this article,
including
Andr\'{e} Hernich and Luc Segoufin.
He also thanks D\'{a}niel Marx for prior collaboration~\cite{ChenMarx13-blocksorted}.

\bibliographystyle{ACM-Reference-Format}
\bibliography{../../hubiebib}


\begin{thebibliography}{28}

%%% the Web address.

\ifx \showCODEN    \undefined \def \showCODEN     #1{\unskip}     \fi
\ifx \showDOI      \undefined \def \showDOI       #1{#1}\fi
\ifx \showISBNx    \undefined \def \showISBNx     #1{\unskip}     \fi
\ifx \showISBNxiii \undefined \def \showISBNxiii  #1{\unskip}     \fi
\ifx \showISSN     \undefined \def \showISSN      #1{\unskip}     \fi
\ifx \showLCCN     \undefined \def \showLCCN      #1{\unskip}     \fi
\ifx \shownote     \undefined \def \shownote      #1{#1}          \fi
\ifx \showarticletitle \undefined \def \showarticletitle #1{#1}   \fi
\ifx \showURL      \undefined \def \showURL       {\relax}        \fi
% invisible to TeX
\providecommand\bibfield[2]{#2}
\providecommand\bibinfo[2]{#2}
\providecommand\natexlab[1]{#1}
\providecommand\showeprint[2][]{arXiv:#2}

\bibitem[\protect\citeauthoryear{Abiteboul, Hull, and Vianu}{Abiteboul
  et~al\mbox{.}}{1995}]%
        {AbiteboulHullVianu95-foundationsdatabases}
\bibfield{author}{\bibinfo{person}{S. Abiteboul}, \bibinfo{person}{R. Hull},
  {and} \bibinfo{person}{V. Vianu}.} \bibinfo{year}{1995}\natexlab{}.
\newblock \bibinfo{booktitle}{\emph{Foundations of Databases}}.
\newblock \bibinfo{publisher}{Addison-Wesley}.
\newblock


\bibitem[\protect\citeauthoryear{Bodirsky and K\'ara}{Bodirsky and
  K\'ara}{2010}]%
        {BodirskyKara10-temporal}
\bibfield{author}{\bibinfo{person}{Manuel Bodirsky} {and} \bibinfo{person}{Jan
  K\'ara}.} \bibinfo{year}{2010}\natexlab{}.
\newblock \showarticletitle{The complexity of temporal constraint satisfaction
  problems}.
\newblock \bibinfo{journal}{\emph{J. ACM}} \bibinfo{volume}{57},
  \bibinfo{number}{2} (\bibinfo{year}{2010}).
\newblock


\bibitem[\protect\citeauthoryear{Bodirsky, Macpherson, and Thapper}{Bodirsky
  et~al\mbox{.}}{2013}]%
        {BodirskyMT13-semilattice}
\bibfield{author}{\bibinfo{person}{Manuel Bodirsky}, \bibinfo{person}{H.~Dugald
  Macpherson}, {and} \bibinfo{person}{Johan Thapper}.}
  \bibinfo{year}{2013}\natexlab{}.
\newblock \showarticletitle{Constraint satisfaction tractability from
  semi-lattice operations on infinite sets}.
\newblock \bibinfo{journal}{\emph{{ACM} Trans. Comput. Log.}}
  \bibinfo{volume}{14}, \bibinfo{number}{4} (\bibinfo{year}{2013}),
  \bibinfo{pages}{30:1--30:19}.
\newblock


\bibitem[\protect\citeauthoryear{Bova and Chen}{Bova and Chen}{2014}]%
        {BovaChen14-width-ep}
\bibfield{author}{\bibinfo{person}{Simone Bova} {and} \bibinfo{person}{Hubie
  Chen}.} \bibinfo{year}{2014}\natexlab{}.
\newblock \showarticletitle{The Complexity of Width Minimization for
  Existential Positive Queries}. In \bibinfo{booktitle}{\emph{ICDT}}.
  \bibinfo{pages}{235--244}.
\newblock


\bibitem[\protect\citeauthoryear{Bova and Chen}{Bova and Chen}{2015}]%
        {BovaChen15-eplogic}
\bibfield{author}{\bibinfo{person}{Simone Bova} {and} \bibinfo{person}{Hubie
  Chen}.} \bibinfo{year}{2015}\natexlab{}.
\newblock \showarticletitle{The complexity of equivalence, entailment, and
  minimization in existential positive logic}.
\newblock \bibinfo{journal}{\emph{J. Comput. Syst. Sci.}} \bibinfo{volume}{81},
  \bibinfo{number}{2} (\bibinfo{year}{2015}), \bibinfo{pages}{443--457}.
\newblock


\bibitem[\protect\citeauthoryear{Bova and Mogavero}{Bova and Mogavero}{2017}]%
        {BovaMogavero17-herbrand}
\bibfield{author}{\bibinfo{person}{Simone Bova} {and} \bibinfo{person}{Fabio
  Mogavero}.} \bibinfo{year}{2017}\natexlab{}.
\newblock \showarticletitle{Herbrand property, finite quasi-Herbrand models,
  and a Chandra-Merlin theorem for quantified conjunctive queries}. In
  \bibinfo{booktitle}{\emph{32nd Annual {ACM/IEEE} Symposium on Logic in
  Computer Science, {LICS} 2017, Reykjavik, Iceland, June 20-23, 2017}}.
  \bibinfo{pages}{1--12}.
\newblock


\bibitem[\protect\citeauthoryear{Calvanese, {De Giacomo}, Lenzerini, and
  Vardi}{Calvanese et~al\mbox{.}}{2003}]%
        {CGLV03-view-based-containment}
\bibfield{author}{\bibinfo{person}{Diego Calvanese}, \bibinfo{person}{Giuseppe
  {De Giacomo}}, \bibinfo{person}{Maurizio Lenzerini}, {and}
  \bibinfo{person}{Moshe~Y. Vardi}.} \bibinfo{year}{2003}\natexlab{}.
\newblock \showarticletitle{View-based query containment}. In
  \bibinfo{booktitle}{\emph{Proceedings of the Twenty-Second {ACM}
  {SIGACT-SIGMOD-SIGART} Symposium on Principles of Database Systems, June
  9-12, 2003, San Diego, CA, {USA}}}. \bibinfo{pages}{56--67}.
\newblock


\bibitem[\protect\citeauthoryear{Chandra and Merlin}{Chandra and
  Merlin}{1977}]%
        {ChandraMerlin77-optimal}
\bibfield{author}{\bibinfo{person}{Ashok~K. Chandra} {and}
  \bibinfo{person}{Philip~M. Merlin}.} \bibinfo{year}{1977}\natexlab{}.
\newblock \showarticletitle{Optimal Implementation of Conjunctive Queries in
  Relational Data Bases}. In \bibinfo{booktitle}{\emph{Proceddings of
  {STOC}'77}}. \bibinfo{pages}{77--90}.
\newblock


\bibitem[\protect\citeauthoryear{Chen}{Chen}{2014}]%
        {Chen14-existentialpositive}
\bibfield{author}{\bibinfo{person}{Hubie Chen}.}
  \bibinfo{year}{2014}\natexlab{}.
\newblock \showarticletitle{On the complexity of existential positive queries}.
\newblock \bibinfo{journal}{\emph{ACM Trans. Comput. Log.}}
  \bibinfo{volume}{15}, \bibinfo{number}{1} (\bibinfo{year}{2014}).
\newblock


\bibitem[\protect\citeauthoryear{Chen}{Chen}{2017}]%
        {Chen17-jacm-frontier}
\bibfield{author}{\bibinfo{person}{Hubie Chen}.}
  \bibinfo{year}{2017}\natexlab{}.
\newblock \showarticletitle{The Tractability Frontier of Graph-Like First-Order
  Query Sets}.
\newblock \bibinfo{journal}{\emph{J. {ACM}}} \bibinfo{volume}{64},
  \bibinfo{number}{4} (\bibinfo{year}{2017}), \bibinfo{pages}{26:1--26:29}.
\newblock


\bibitem[\protect\citeauthoryear{Chen and Dalmau}{Chen and Dalmau}{2016}]%
        {ChenDalmau16-decomposingquantified}
\bibfield{author}{\bibinfo{person}{Hubie Chen} {and}
  \bibinfo{person}{V\'{\i}ctor Dalmau}.} \bibinfo{year}{2016}\natexlab{}.
\newblock \showarticletitle{Decomposing Quantified Conjunctive (or Disjunctive)
  Formulas}.
\newblock \bibinfo{journal}{\emph{{SIAM} J. Comput.}} \bibinfo{volume}{45},
  \bibinfo{number}{6} (\bibinfo{year}{2016}), \bibinfo{pages}{2066--2086}.
\newblock


\bibitem[\protect\citeauthoryear{Chen and Grohe}{Chen and Grohe}{2010}]%
        {ChenGrohe10-succinct}
\bibfield{author}{\bibinfo{person}{Hubie Chen} {and} \bibinfo{person}{Martin
  Grohe}.} \bibinfo{year}{2010}\natexlab{}.
\newblock \showarticletitle{Constraint Satisfaction with Succinctly Specified
  Relations}.
\newblock \bibinfo{journal}{\emph{J. Comput. System Sci.}}
  \bibinfo{volume}{76}, \bibinfo{number}{8} (\bibinfo{year}{2010}),
  \bibinfo{pages}{847--860}.
\newblock


\bibitem[\protect\citeauthoryear{Chen, Madelaine, and Martin}{Chen
  et~al\mbox{.}}{2015}]%
        {ChenMadelaineMartin15-containment}
\bibfield{author}{\bibinfo{person}{Hubie Chen}, \bibinfo{person}{Florent~R.
  Madelaine}, {and} \bibinfo{person}{Barnaby Martin}.}
  \bibinfo{year}{2015}\natexlab{}.
\newblock \showarticletitle{Quantified Constraints and Containment Problems}.
\newblock \bibinfo{journal}{\emph{Logical Methods in Computer Science}}
  \bibinfo{volume}{11}, \bibinfo{number}{3} (\bibinfo{year}{2015}).
\newblock


\bibitem[\protect\citeauthoryear{Chen and Marx}{Chen and Marx}{2013}]%
        {ChenMarx13-blocksorted}
\bibfield{author}{\bibinfo{person}{Hubie Chen} {and} \bibinfo{person}{D\'aniel
  Marx}.} \bibinfo{year}{2013}\natexlab{}.
\newblock \showarticletitle{Block-Sorted Quantified Conjunctive Queries}. In
  \bibinfo{booktitle}{\emph{ICALP}}.
\newblock


\bibitem[\protect\citeauthoryear{Chen and Mengel}{Chen and Mengel}{2015}]%
        {ChenMengel15-pp-icdt}
\bibfield{author}{\bibinfo{person}{Hubie Chen} {and} \bibinfo{person}{Stefan
  Mengel}.} \bibinfo{year}{2015}\natexlab{}.
\newblock \showarticletitle{A Trichotomy in the Complexity of Counting Answers
  to Conjunctive Queries}. In \bibinfo{booktitle}{\emph{18th International
  Conference on Database Theory, {ICDT} 2015, March 23-27, 2015, Brussels,
  Belgium}}. \bibinfo{pages}{110--126}.
\newblock


\bibitem[\protect\citeauthoryear{Chen and Mengel}{Chen and Mengel}{2016}]%
        {ChenMengel16-pods-ep-counting}
\bibfield{author}{\bibinfo{person}{Hubie Chen} {and} \bibinfo{person}{Stefan
  Mengel}.} \bibinfo{year}{2016}\natexlab{}.
\newblock \showarticletitle{Counting Answers to Existential Positive Queries: A
  Complexity Classification}. In \bibinfo{booktitle}{\emph{Proceedings of the
  35th ACM SIGMOD-SIGACT-SIGAI Symposium on Principles of Database Systems}}.
  \bibinfo{pages}{315--326}.
\newblock


\bibitem[\protect\citeauthoryear{Chen and Mengel}{Chen and Mengel}{2017}]%
        {ChenMengel17-lics-logic-counting}
\bibfield{author}{\bibinfo{person}{Hubie Chen} {and} \bibinfo{person}{Stefan
  Mengel}.} \bibinfo{year}{2017}\natexlab{}.
\newblock \showarticletitle{The logic of counting query answers}. In
  \bibinfo{booktitle}{\emph{32nd Annual {ACM/IEEE} Symposium on Logic in
  Computer Science, {LICS} 2017, Reykjavik, Iceland, June 20-23, 2017}}.
  \bibinfo{pages}{1--12}.
\newblock


\bibitem[\protect\citeauthoryear{Chen and M{\"{u}}ller}{Chen and
  M{\"{u}}ller}{2015}]%
        {ChenMueller15-fineclass}
\bibfield{author}{\bibinfo{person}{Hubie Chen} {and} \bibinfo{person}{Moritz
  M{\"{u}}ller}.} \bibinfo{year}{2015}\natexlab{}.
\newblock \showarticletitle{The Fine Classification of Conjunctive Queries and
  Parameterized Logarithmic Space}.
\newblock \bibinfo{journal}{\emph{{TOCT}}} \bibinfo{volume}{7},
  \bibinfo{number}{2} (\bibinfo{year}{2015}), \bibinfo{pages}{7}.
\newblock


\bibitem[\protect\citeauthoryear{Chen and M{\"{u}}ller}{Chen and
  M{\"{u}}ller}{2017a}]%
        {ChenMueller17-hierarchy}
\bibfield{author}{\bibinfo{person}{Hubie Chen} {and} \bibinfo{person}{Moritz
  M{\"{u}}ller}.} \bibinfo{year}{2017}\natexlab{a}.
\newblock \showarticletitle{One Hierarchy Spawns Another: Graph Deconstructions
  and the Complexity Classification of Conjunctive Queries}.
\newblock \bibinfo{journal}{\emph{{ACM} Trans. Comput. Log.}}
  \bibinfo{volume}{18}, \bibinfo{number}{4} (\bibinfo{year}{2017}),
  \bibinfo{pages}{29:1--29:37}.
\newblock


\bibitem[\protect\citeauthoryear{Chen and M{\"{u}}ller}{Chen and
  M{\"{u}}ller}{2017b}]%
        {ChenMueller17-embedding-path}
\bibfield{author}{\bibinfo{person}{Hubie Chen} {and} \bibinfo{person}{Moritz
  M{\"{u}}ller}.} \bibinfo{year}{2017}\natexlab{b}.
\newblock \showarticletitle{The Parameterized Space Complexity of Embedding
  Along a Path}.
\newblock \bibinfo{journal}{\emph{Theory Comput. Syst.}} \bibinfo{volume}{61},
  \bibinfo{number}{3} (\bibinfo{year}{2017}), \bibinfo{pages}{851--870}.
\newblock


\bibitem[\protect\citeauthoryear{Flum and Grohe}{Flum and Grohe}{2006}]%
        {FlumGrohe06-parameterizedcomplexity}
\bibfield{author}{\bibinfo{person}{J. Flum} {and} \bibinfo{person}{M. Grohe}.}
  \bibinfo{year}{2006}\natexlab{}.
\newblock \bibinfo{booktitle}{\emph{Parameterized Complexity Theory}}.
\newblock \bibinfo{publisher}{Springer}.
\newblock


\bibitem[\protect\citeauthoryear{Grohe}{Grohe}{2007}]%
        {Grohe07-otherside}
\bibfield{author}{\bibinfo{person}{Martin Grohe}.}
  \bibinfo{year}{2007}\natexlab{}.
\newblock \showarticletitle{The complexity of homomorphism and constraint
  satisfaction problems seen from the other side}.
\newblock \bibinfo{journal}{\emph{J. ACM}} \bibinfo{volume}{54},
  \bibinfo{number}{1} (\bibinfo{year}{2007}).
\newblock


\bibitem[\protect\citeauthoryear{Hedman}{Hedman}{2004}]%
        {Hedman04-firstcourselogic}
\bibfield{author}{\bibinfo{person}{Shawn Hedman}.}
  \bibinfo{year}{2004}\natexlab{}.
\newblock \bibinfo{booktitle}{\emph{A First Course in Logic: An Introduction to
  Model Theory, Proof Theory, Computability, and Complexity (Oxford Texts in
  Logic)}}.
\newblock \bibinfo{publisher}{Oxford University Press, Inc.},
  \bibinfo{address}{New York, NY, USA}.
\newblock
\showISBNx{0198529813}


\bibitem[\protect\citeauthoryear{Lenzerini}{Lenzerini}{2002}]%
        {Lenzerini02-integration-theoretical}
\bibfield{author}{\bibinfo{person}{Maurizio Lenzerini}.}
  \bibinfo{year}{2002}\natexlab{}.
\newblock \showarticletitle{Data Integration: {A} Theoretical Perspective}. In
  \bibinfo{booktitle}{\emph{Proceedings of the Twenty-first {ACM}
  {SIGACT-SIGMOD-SIGART} Symposium on Principles of Database Systems, June 3-5,
  Madison, Wisconsin, {USA}}}. \bibinfo{pages}{233--246}.
\newblock


\bibitem[\protect\citeauthoryear{Levy, Mendelzon, Sagiv, and Srivastava}{Levy
  et~al\mbox{.}}{1995}]%
        {LMSS95-answering-queries-using-views}
\bibfield{author}{\bibinfo{person}{Alon~Y. Levy}, \bibinfo{person}{Alberto~O.
  Mendelzon}, \bibinfo{person}{Yehoshua Sagiv}, {and} \bibinfo{person}{Divesh
  Srivastava}.} \bibinfo{year}{1995}\natexlab{}.
\newblock \showarticletitle{Answering Queries Using Views}. In
  \bibinfo{booktitle}{\emph{Proceedings of the Fourteenth {ACM}
  {SIGACT-SIGMOD-SIGART} Symposium on Principles of Database Systems, May
  22-25, 1995, San Jose, California, {USA}}}. \bibinfo{pages}{95--104}.
\newblock


\bibitem[\protect\citeauthoryear{Marx}{Marx}{2013}]%
        {Marx13-hypergraph-csp-jacm}
\bibfield{author}{\bibinfo{person}{D{\'{a}}niel Marx}.}
  \bibinfo{year}{2013}\natexlab{}.
\newblock \showarticletitle{Tractable Hypergraph Properties for Constraint
  Satisfaction and Conjunctive Queries}.
\newblock \bibinfo{journal}{\emph{J. {ACM}}} \bibinfo{volume}{60},
  \bibinfo{number}{6} (\bibinfo{year}{2013}), \bibinfo{pages}{42}.
\newblock


\bibitem[\protect\citeauthoryear{Papadimitriou}{Papadimitriou}{1995}]%
        {Papadimitriou95-complexity}
\bibfield{author}{\bibinfo{person}{C.H. Papadimitriou}.}
  \bibinfo{year}{1995}\natexlab{}.
\newblock \bibinfo{booktitle}{\emph{{Computational Complexity}}}.
\newblock \bibinfo{publisher}{Addison-Wesley}.
\newblock


\bibitem[\protect\citeauthoryear{Sagiv and Yannakakis}{Sagiv and
  Yannakakis}{1980}]%
        {SagivYannakakis80-equivalences}
\bibfield{author}{\bibinfo{person}{Yehoshua Sagiv} {and}
  \bibinfo{person}{Mihalis Yannakakis}.} \bibinfo{year}{1980}\natexlab{}.
\newblock \showarticletitle{Equivalences Among Relational Expressions with the
  Union and Difference Operators}.
\newblock \bibinfo{journal}{\emph{J. {ACM}}} \bibinfo{volume}{27},
  \bibinfo{number}{4} (\bibinfo{year}{1980}), \bibinfo{pages}{633--655}.
\newblock


\end{thebibliography}

\appendix

\section{Parameterized entailment problems}

\newcommand{\para}[1]{\mathsf{para}\textup{-}#1}

Here, we explore an implication that the selfish models property has
in the setting of parameterized complexity theory.
Here, we deal with the situation where the entailment problems are parameterized
by the first sentence.

Let $\Sigma$ be an alphabet over which strings
and languages are formed.
Define a \emph{parameterization} to be a 
polynomial-time computable map $\kappa: \Sigma^* \to \Sigma^*$.
Define a \emph{parameterized problem} to be a pair $(Q, \kappa)$ where
$Q$ is a language and $\kappa$ is a parameterization.
As we are about to deal with both classical complexity classes and 
parameterized complexity classes, which contain parameterized problems,
let us define a \emph{classical complexity class} as a class of computable languages.
For each classical complexity class $\fancyc$, define $\para{\fancyc}$
to be the parameterized complexity class that contains a parameterized problem $(Q, \kappa)$
if there exists a computable map $c: \Sigma^* \to \Sigma^*$ and a language $Q' \in \fancyc$ of pairs
such that, for each $x \in \Sigma^*$, it holds that
$x \in Q$ if and only if $(c(\kappa(x)), x) \in Q'$.
Essentially, this means that membership of a string $x$ in $Q$ can be decided in the class $\fancyc$
when the string $x$ is presented along with an advice string 
$c(\kappa(x))$ that depends only on its parameter $\kappa(x)$.
It is known that $\para{\P}$ is equal to the parameterized compleixty class 
$\mathsf{FPT}$~\cite[Chapter 1]{FlumGrohe06-parameterizedcomplexity}.

Let $\pi_1$ be the parameterization that, given a pair, returns the first entry,
that is, such that $\pi_1(\phi,\psi) = \phi$.
\begin{itemize}
\item 
Define $\pentail(\Phi,\Psi)$ as the parameterized problem
$(\entail(\Phi,\Psi),\pi_1)$.

\item 
Define $\pfinentail(\Phi,\Psi)$ as the parameterized problem
$(\finentail(\Phi,\Psi),\pi_1)$.
\end{itemize}
We have the following.

\begin{prop}
\label{prop:pentail}
Suppose that $(\Phi,\Psi)$ is a pair of logics that has the selfish models property
via $(\fancyc,\fancyc')$ where the function $p$ is the constant function $\epsilon$.
Then, each of the two problems 
$\pentail(\Phi,\Psi)$,
$\pfinentail(\Phi,\Psi)$
is in $\para{(\P^{\wedge \fancyc'})}$.
\end{prop}

\begin{proof}
Let $c$ be the computable function where $c(\phi) = s(\phi,\epsilon)$.
Consider the language $Q'$ that contains a pair $(S, \psi)$ when $S$ is a set of structures
such that, for each $\relb \in S$, it holds that $\relb \models \psi$.
We have that $Q' \in \P^{\wedge \fancyc'}$, since in polynomial time it is possible,
given a pair $(S,\psi)$, to check membership in $Q'$ by looping over each structure $\relb \in S$
and check, using an $L'$-oracle, whether $\relb \models \psi$.
The language $Q'$ witnesses that each of the given problems is in 
$\para{\P^{\wedge \fancyc'}}$, by the proof of Proposition~\ref{prop:smp-complexity}.
\end{proof}

\begin{example}
From Example~\ref{ex:epq-epq-complexity} and Proposition~\ref{prop:pentail},
we have that each of the two problems
$$\pentail(\epq,\epq), \pfinentail(\epq,\epq)$$
is in $\para{\P^{\wedge \NP}} = \para{\NP}$.
\end{example}

\begin{example}
From Example~\ref{ex:epq-acq-complexity} and Proposition~\ref{prop:pentail},
we have that each of the two problems
$$\pentail(\epq,\acq), \pfinentail(\epq,\acq)$$
is in $\para{\P^{\wedge \P}} = \para{\P}$.
\end{example}

\end{document}